\documentclass[letterpaper,journal]{IEEEtran}
\usepackage{amsmath,amsfonts}
\usepackage{amssymb}
\usepackage{amsthm}
\usepackage{cite}
\usepackage{footnote}
\usepackage{stfloats}
\usepackage{array}
\usepackage{enumerate}
\usepackage{multirow}
\usepackage{balance}
\usepackage{algorithm}
\usepackage{algpseudocode}
\usepackage{graphicx}
\usepackage{subfigure}
\usepackage{textcomp}
\usepackage{color}
\usepackage{xcolor}
\usepackage{tabularx}
\usepackage{booktabs}
\usepackage{epsfig}
\usepackage{verbatim}
\usepackage{hyperref}
\usepackage{epstopdf}
\usepackage{makecell}

\providecommand{\subfloat}[2][]{\subfigure[#1]{#2}}

\newcommand{\Ex}{\mathbb{E}}
\newcommand{\T}{^{\mathsf{T}}}
\newcommand{\diag}{\operatorname{diag}}
\newcommand{\CN}{\mathcal{CN}}
\newcommand{\Nc}{\mathcal{N}}
\newcommand{\ind}{\mathbb{I}}
\newcommand{\rmd}{\mathrm{d}}

\theoremstyle{definition}
\newtheorem{theorem}{Theorem}

\begin{document}
\bstctlcite{IEEEexample:BSTcontrol}

\title{World Models as Non-Fading Diversity: Probabilistic 3D JEPA for Hybrid Digital-Analog Semantic Communication}

\author{Yunfan~Bai, Yuwen~Qian, Cheng~Zeng, Yiyang~Ni, Zhaohui~Yang, Shuning~Zhang, Feng~Shu, and Jun~Li

\thanks{Yunfan~Bai, Yuwen~Qian, Cheng~Zeng, and Shuning~Zhang are with the School of Electronic and Optical Engineering, Nanjing University of Science and Technology, Nanjing 210094, China (e-mail: \{baiyunfan, admon, czeng, zhangshuning\}@njust.edu.cn).}

\thanks{Yiyang~Ni is with the School of Computer Engineering, Jiangsu Second Normal University, Nanjing 210037, China (e-mail: niyy@jssnu.edu.cn).}

\thanks{Zhaohui~Yang is with the College of Information Science and Electronic Engineering, Zhejiang University, Hangzhou, Zhejiang 310027, China (e-mail: yang\_zhaohui@zju.edu.cn).}

\thanks{Feng~Shu is with the School of Information and Communication Engineering and Collaborative Innovation Center of Information Technology, Hainan University, Haikou 570228, China, and also with the School of Electronic and Optical Engineering, Nanjing University of Science and Technology, Nanjing 210094, China (e-mail: shufeng0101@163.com).}

\thanks{Jun~Li is with the School of Information Science and Engineering, Southeast University, Nanjing 210096, China (e-mail: jun.li@seu.edu.cn).}

}

\maketitle

\begin{abstract}
Collaborative three-dimensional~(3D) perception with multiple edge nodes underpins low-altitude urban monitoring and cooperative driving.
However, the lightweight nodes are constrained in computation and uplink bandwidth, and the semantics conveyed in each individual frame are vulnerable to deep fading.
To overcome these limitations, we propose a multi-node hybrid digital-analog~(HDA) semantic communication~(SemCom) framework, where each node transmits Slepian--Wolf coded semantic decisions over a digital layer and linear measurements of latent vectors over an analog layer.
At the fusion center, a probabilistic 3D joint-embedding predictive architecture~(JEPA) world model serves as the decoder side information of both layers and plans the transmission by feeding back the posterior error probabilities, while the nodes remain stateless.
Unlike the measurements received over block-fading links, the world-model prior is proved to be equivalent to a non-fading diversity branch for the fused semantic decision, where the error probability is derived in an exact integral form.
To determine the fusion update and the JEPA training criterion, a closed-form expression of the minimum mean square error~(MMSE) distortion is derived for analog decoding with the world-model prior under Rayleigh block fading.
Simulation results show that the proposed framework improves the mean intersection over union of 3D semantic mapping by up to 32.2\% over state-of-the-art SemCom baselines, and remains robust at low signal-to-noise ratios with a lightweight transmit module at each node.
The source code and interactive demonstrations are available at \url{https://jepa-wm-semcom.github.io/}.
\end{abstract}


\section{Introduction}\label{sec:intro}

\IEEEPARstart{T}{he} low-altitude economy and cooperative driving rely on a real-time three-dimensional~(3D) understanding of the physical environment, which is expected to make environmental awareness a native capability of the sixth-generation~(6G) wireless networks alongside data transmission~\cite{liu2022isac}.
Due to occlusions and the limited sensing range of a single node, multiple unmanned aerial vehicles~(UAVs) and vehicles observe a common scene from different viewpoints and upload the observations to an edge fusion center, where a 3D semantic map is constructed~\cite{li2022v2xsim,tang2026multiview}.
Since the raw multimodal observations of all nodes far exceed the capacity of the wireless uplinks, semantic communication~(SemCom) extracts and transmits the features that determine the task performance instead of the pixels~\cite{gunduz2023beyond}.
Building upon this paradigm, semantic modulation has been further explored to deliver scene-level semantics to the receiver~\cite{bai2026cosmic}.

With the advances in deep learning, SemCom has evolved from the reconstruction of a single image by deep joint source-channel coding~(DeepJSCC)~\cite{bourtsoulatze2019deepjscc} to task-oriented transmission among multiple nodes~\cite{xie2022mudeepsc}.
In collaborative perception, the observations of different nodes and consecutive frames are highly correlated, since most urban surfaces are static and observed repeatedly from overlapping views.
While the correlation leaves considerable redundancy in the uploaded content, the lightweight nodes are subject to stringent constraints on computation and uplink bandwidth, and block fading makes the reliability of the received signals vary across nodes and frames.
Consequently, the core challenge of multi-node SemCom lies in jointly designing the semantic transmission at the nodes and the perception fusion at the center.

For collaborative perception, existing SemCom schemes have been devoted to reducing the transmitted content and improving the transmission reliability over fading channels.
In particular, spatial confidence maps were designed to select the perceptually critical feature locations~\cite{hu2022where2comm}.
To combat channel fading, the task-relevant features selected by an importance network were directly mapped into analog channel symbols~\cite{gan2026scomcp}.
In digital SemCom, the quantized features were protected by channel codes, and the unreliable features were discarded to mitigate the cliff effect~\cite{gan2026cods}.
Hybrid digital-analog~(HDA) SemCom further conveyed the basic semantics over a digital branch and the residual details over an analog branch~\cite{xie2025hda}.
However, the above schemes encode and decode each frame independently, and thus the content that remains unchanged across frames is transmitted repeatedly within the limited uplink bandwidth.
Moreover, the features corrupted by deep fading are unrecoverable from the signals of a single frame, which leads to a severe loss of perception accuracy at low signal-to-noise ratios~(SNRs).

At the fusion center, the signals of multiple modalities and views are further combined to complete the perception.
To exploit the complementarity among modalities, visible and thermal semantic signals were superimposed over a multi-antenna uplink and directly fused for segmentation~\cite{wu2026mmfusion}.
For multiple devices observing the same target, the task-relevant features were extracted under a distributed information bottleneck for joint inference at the edge server~\cite{shao2023vddib}.
With over-the-air computation, multi-view pooling was realized directly over fading channels with an analysis of the aggregation error~\cite{liu2024airpooling}.
Under link interruptions, the missing collaborative features were predicted from the fused features of several previous frames~\cite{ren2024incop}.
Across transmissions, the previously received semantic features were stored in a memory module as the decoding context~\cite{xie2023memory}.
Nevertheless, the fusion in the above works relies on learned networks or fixed pooling operators without an explicit relationship to the link reliability, and thus the fused result is sensitive to the signals received over deeply faded links.
Moreover, the temporal information is confined to the features of a few previous frames, which is insufficient to recover the regions that remain occluded over a long period.

Beyond the signals received in the current frame, the knowledge available at the receiver provides side information for decoding.
Distributed source coding theory established that the side information at the decoder reduces the coding rate without being known to the encoder~\cite{slepian1973noiseless,wyner1976rate}.
Following this principle, a correlated image captured by another camera was employed as the decoder side information of learned joint source-channel coding~\cite{yilmaz2024deepjsccwz,shi2025rwzc}.
To extend the knowledge over time, a world foundation model was deployed at the receiver to generate the subsequent frames and skip the predictable transmissions~\cite{jiang2026wmsemcom}.
With identical world models running at both ends, each node transmitted the features at the locations with large prediction errors~\cite{luo2026mirrorcomm}.
Meanwhile, the joint-embedding predictive architecture~(JEPA) builds world models by predicting the representation of a target from the context in the latent space~\cite{lecun2022path}.
JEPA was further adopted to predict the embeddings uploaded by remote devices and to pretrain vehicular perception models~\cite{girgis2026tsjepa,mayumu2026v2xjepa}.
Although the above schemes exploit the knowledge at the receiver, running identical world models at both ends burdens the lightweight nodes and makes the states at both ends diverge under channel errors, while the point predictions provide no uncertainty to be weighed against the reliability of the received signals under fading.
More fundamentally, the impact of a world-model prior on the decoding distortion and the fusion error probability over fading channels has not been characterized, and a probabilistic 3D world model that serves as the decoder side information across nodes and frames is still unavailable.

To bridge the above gaps, we leverage the key observation that the scene knowledge accumulated at the fusion center predicts a considerable portion of the content in each frame.
Thus, a probabilistic 3D JEPA world model is exploited at the fusion center as the decoder side information of multi-node SemCom, where the accumulated knowledge participates in decoding and guides the transmission without storage at the nodes.
Our main contributions are summarized as follows:
\begin{itemize}
\item We propose a multi-node HDA SemCom framework with a 3D JEPA world model at the fusion center, where each lightweight node transmits Slepian--Wolf coded semantic decisions over the digital layer and linear measurements of latent vectors over the analog layer. The fusion center decodes both layers with the world-model predictions as the side information and feeds back the posterior error probabilities to plan the transmission.

\item To characterize the impact of the world-model prior on analog decoding, we derive the minimum mean square error~(MMSE) distortion in closed form under Rayleigh block fading. The result reveals that the predictive variances of the unmeasured directions dominate the distortion with few measurements, which leads to the information-form fusion update and the predictive negative log-likelihood~(NLL) criterion of JEPA training.

\item We prove that the world-model prior is equivalent to a non-fading diversity branch, which is established by deriving the error probability of the semantic decision fused over multiple nodes and frames in an exact integral form. Based on the analysis, the fusion rule and the feedback metric are specified, and the original problem is transformed into a tractable learning problem.

\item We construct a probabilistic 3D JEPA world model, where the predictor outputs the predictive distribution of each latent vector from a recursively updated world state of Gaussian voxel posteriors and multi-scale 3D cell statistics. Moreover, we develop a semantic decision module that combines the class marginal likelihoods of a Gaussian class model with a learnable residual, and train the entire model by an end-to-end learning algorithm.
\end{itemize}

\textit{Notations:} Vectors and matrices are denoted by boldface lowercase and uppercase letters, respectively.
The operators $(\cdot)\T$ and $\Ex[\cdot]$ denote the transpose and the expectation, while $\mathbf{I}_d$ and $\ind\{\cdot\}$ denote the $d\times d$ identity matrix and the indicator function.
Moreover, $\Nc(\cdot,\cdot)$ and $\CN(\cdot,\cdot)$ denote the real and the circularly symmetric complex Gaussian distributions.

\section{System Model}\label{sec:system}
\vspace{-0.25em}

\begin{figure}[!t]
\centering
\includegraphics[width=0.88\columnwidth]{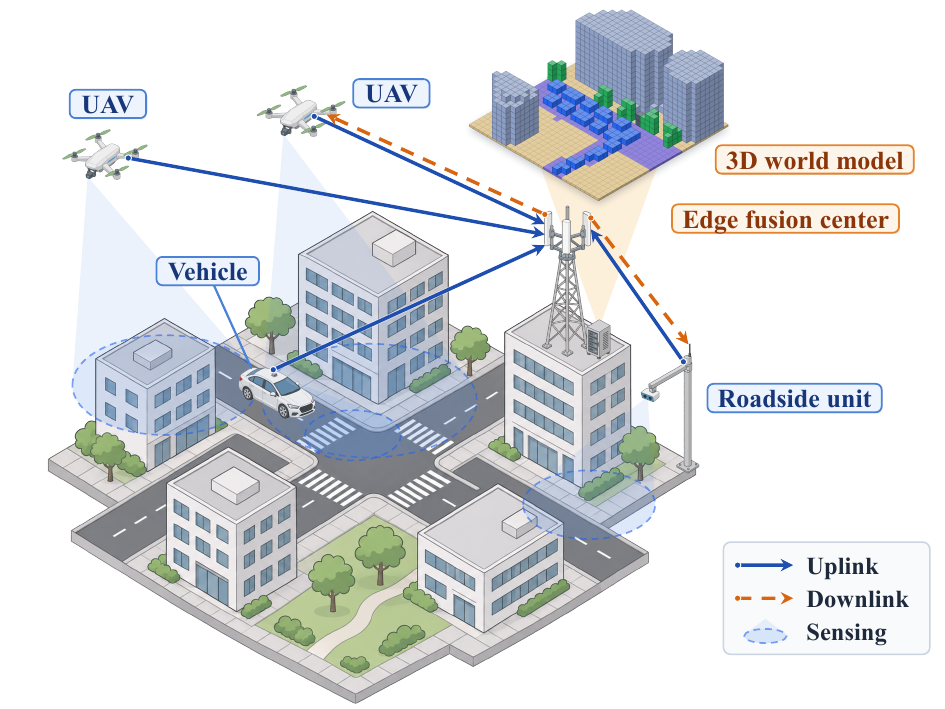}
\vspace{-0.4em}
\caption{System model of the multi-node multimodal SemCom with a 3D world model at the edge fusion center.}
\label{system_model}
\vspace{-0.6em}
\end{figure}

As shown in Fig.~\ref{system_model}, we consider a multi-node SemCom system that consists of an edge fusion center and $U$ edge nodes indexed by $\mathcal{U}=\{1,\dots,U\}$, where the nodes include UAVs, vehicles, and roadside units.
The nodes observe a common 3D scene with multimodal sensors and transmit the semantic information over wireless uplinks, while the fusion center constructs the 3D semantic map and feeds back the posterior error probabilities of the semantic decisions over the downlink.
Due to the limited computation capability, each node caches the latest feedback without storing the previous frames, whereas the fusion center maintains the scene state.

\subsection{Multimodal Observation and Semantic Encoding}\label{subsec:encoding}
\vspace{-0.25em}

Let $\mathbf{o}_{u,t}=\{\mathbf{o}^{(m)}_{u,t}\}_{m=1}^{M}$ denote the observation of node $u$ in frame $t$ with $M$ modalities, where at least one modality provides the depth.
Each observation is partitioned into $N$ tokens indexed by $\mathcal{J}=\{1,\dots,N\}$, where each token covers a patch of pixels.
With the depth and the node pose, token $j$ is mapped to a 3D point $\mathbf{p}_{u,j,t}\in\mathbb{R}^3$ in the world coordinate system, where the node poses and the 3D points of all tokens are assumed to be available at the fusion center.
Moreover, the 3D space is divided into cubic voxels with edge length $a_0$, where $v=v(u,j,t)$ denotes the voxel that contains $\mathbf{p}_{u,j,t}$ and $y_{v,t}\in\mathcal{C}=\{1,\dots,C\}$ denotes the semantic class of voxel $v$ in frame $t$.

At node $u$, a multimodal encoder fuses all modalities into the feature $\mathbf{s}_{u,j,t}$ of each token, from which a classification head outputs the local semantic decision as
\begin{equation}\label{eq:dec}
\hat{y}_{u,j,t}=\arg\max_{c\in\mathcal{C}}\,p_{\mathrm{E}}(c\mid\mathbf{s}_{u,j,t}),
\end{equation}
where $p_{\mathrm{E}}(c\mid\mathbf{s}_{u,j,t})$ denotes the predicted class probability.
Meanwhile, a linear projection head $f_{\boldsymbol{\theta}}$ with parameters $\boldsymbol{\theta}$ maps the feature to a $d$-dimensional latent vector as
\begin{equation}\label{eq:latent}
\mathbf{z}_{u,j,t}=f_{\boldsymbol{\theta}}(\mathbf{s}_{u,j,t})\in\mathbb{R}^{d}.
\end{equation}

\subsection{Hybrid Digital-Analog Transmission}\label{subsec:hda}
\vspace{-0.25em}

Since the discrete decisions have low entropy and the fidelity of the continuous latents varies smoothly with the channel quality, we adopt the HDA transmission~\cite{wilson2010hdawz} with a digital layer for the decisions and an analog layer for the latents.
Let $B$ denote the number of complex data symbols of each node per frame, where $B/N$ is termed the bandwidth ratio.
Each frame consists of $n^{\mathrm{b}}=\lceil B/L\rceil$ fading blocks with $L_{\mathrm{p}}$ pilot symbols and $L$ data symbols each.

In the digital layer, the decision sequence is compressed by source coding and then mapped into complex symbols with unit average power through channel coding and modulation.
All nodes adopt the same rate of $R_t$ bits per complex symbol in frame $t$, and thus the digital layer of each node occupies $n^{\mathrm{d}}_{t}$ blocks of $LR_t$ bits.
In the analog layer, each node takes linear measurements of the latent of each token as
\begin{equation}\label{eq:meas}
\mathbf{x}_{u,j,t}=\mathbf{A}_{u,j,t}\mathbf{z}_{u,j,t}\in\mathbb{R}^{k_{u,j,t}},
\end{equation}
where $\mathbf{A}_{u,j,t}\in\mathbb{R}^{k_{u,j,t}\times d}$ denotes the measurement matrix with $\mathbf{A}_{u,j,t}\mathbf{A}_{u,j,t}\T=\mathbf{I}_{k_{u,j,t}}$, and $k_{u,j,t}\in\{0,1,\dots,K\}$ denotes the number of measurements with the maximum $K\le d$.
Every two real measurements are scaled by $1/\sqrt{2}$ and transmitted without quantization as the in-phase and quadrature~(I/Q) components of one complex symbol.

Both layers are arranged into one frame by a multiplexer~(MUX) in a time-division manner, where the first $n^{\mathrm{d}}_{t}$ blocks carry the digital layer and the remaining blocks carry the analog layer.
Thus, the numbers of measurements satisfy
\begin{equation}\label{eq:budget}
\sum_{j\in\mathcal{J}}k_{u,j,t}=\min\!\left\{2B,\,2L\big(n^{\mathrm{b}}-n^{\mathrm{d}}_{t}\big)\right\}.
\end{equation}
Furthermore, the numbers of measurements are determined from the feedback $\boldsymbol{\Upsilon}_{t-1}$ of the previous frame, the 3D points, and the number of digital blocks as
\begin{equation}\label{eq:kfun}
\{k_{u,j,t}\}_{j\in\mathcal{J}}=\kappa\big(\boldsymbol{\Upsilon}_{t-1},\{\mathbf{p}_{u,j,t}\}_{j\in\mathcal{J}},n^{\mathrm{d}}_{t}\big),
\end{equation}
where $\kappa(\cdot)$ denotes the allocation rule with the inputs known to the fusion center, and thus no uplink signaling is required.

\subsection{Channel Model}\label{subsec:channel}
\vspace{-0.25em}

The uplinks are modeled as Rayleigh block-fading channels, where the channel remains constant within a block and varies independently across blocks.
For the $i$-th data symbol $\xi_{u,b,i}$ in block $b$ of node $u$, the received signal is
\begin{equation}\label{eq:ch}
\tilde{\xi}_{u,b,i}=\alpha_{u,b}\xi_{u,b,i}+w_{u,b,i},
\end{equation}
where $\alpha_{u,b}\sim\CN(0,1)$ and $w_{u,b,i}\sim\CN(0,\gamma^{-1})$ denote the channel coefficient and the additive white Gaussian noise, respectively.
Accordingly, $\gamma$ is the average receive SNR and the block gain $X_{u,b}=|\alpha_{u,b}|^2$ is exponentially distributed with unit mean.
The fusion center estimates $\alpha_{u,b}$ from the pilots and equalizes the data symbols.
Then, a demultiplexer~(DEMUX) forwards the digital blocks to the channel decoder and recovers the measurements from the analog blocks.

For the digital layer, the loss of a practical channel code relative to the capacity is captured by an SNR gap $G$.
Thus, block $b$ of node $u$ is correctly decoded if and only if
\begin{equation}\label{eq:outage}
\log_2\!\left(1+\frac{\gamma X_{u,b}}{G}\right)\ge R_{t}
\end{equation}
holds, while all decisions in the block are lost otherwise.
For the analog layer, the measurements of token $j$ are received as
\begin{equation}\label{eq:rx}
\mathbf{r}_{u,j,t}=\mathbf{A}_{u,j,t}\mathbf{z}_{u,j,t}+\mathbf{w}_{u,j,t},
\end{equation}
where $\mathbf{w}_{u,j,t}\sim\Nc(\mathbf{0},\boldsymbol{\Sigma}^{\mathrm{w}}_{u,j,t})$ denotes the equivalent noise after equalization.
Specifically, $\boldsymbol{\Sigma}^{\mathrm{w}}_{u,j,t}$ is diagonal with the entries
\begin{equation}\label{eq:noisevar}
\big[\boldsymbol{\Sigma}^{\mathrm{w}}_{u,j,t}\big]_{ii}=\frac{1}{\gamma X_{u,b_i}},
\end{equation}
where $b_i$ denotes the block that carries the $i$-th measurement.

\subsection{Edge Fusion Center and Downlink Feedback}\label{subsec:center}
\vspace{-0.25em}

The fusion center processes the frames sequentially from an empty world state $W_0$.
Let
\begin{equation}\label{eq:rxset}
\mathcal{Y}_t=\big\{\mathbf{r}_{u,j,t},\boldsymbol{\Sigma}^{\mathrm{w}}_{u,j,t},\mathbf{p}_{u,j,t}\big\}_{u,j}\cup\big\{\hat{y}_{u,j,t}\big\}_{(u,j)\in\mathcal{D}_t}
\end{equation}
denote the signals received in frame $t$, where $\mathcal{D}_t$ denotes the set of tokens with correctly decoded decisions.
Then, the world state is updated recursively as
\begin{equation}\label{eq:state}
W_t=\mathcal{F}(W_{t-1},\mathcal{Y}_t),
\end{equation}
where $\mathcal{F}(\cdot)$ denotes the state update rule.
Based on $W_t$, the semantic estimate $\hat{y}_{v,t}$ and the class posterior $p(y_{v,t}\mid W_t)$ of each voxel are obtained.
Finally, the feedback $\boldsymbol{\Upsilon}_t=\mathcal{G}(W_t)$ with the feedback mapping $\mathcal{G}(\cdot)$ is sent to the nodes together with the decoding acknowledgments of the digital layer.

\section{Problem Formulation and Performance Analysis}\label{sec:theory}
\vspace{-0.25em}

\subsection{Problem Formulation}\label{subsec:prob}
\vspace{-0.25em}

We aim to maximize the task metric $\mathcal{Q}$ of the 3D semantic estimates by jointly optimizing the projection head $\boldsymbol{\theta}$ and the allocation rule $\kappa$ at the nodes together with the state update rule $\mathcal{F}$ and the feedback mapping $\mathcal{G}$ at the fusion center, where $\mathcal{Q}$ is the mean intersection over union~(mIoU) for 3D semantic segmentation.
Under the constraints on the channel uses and the transmit power, the optimization problem is formulated as
\begin{equation}\label{eq:P1}
\begin{aligned}
(\mathcal{P}_1):\ \max_{\substack{\boldsymbol{\theta},\,\mathcal{F},\\\mathcal{G},\,\kappa}}\quad &\Ex\Big[\mathcal{Q}\big(\{\hat{y}_{v,t}\},\{y_{v,t}\}\big)\Big]\\
\mathrm{s.t.}\quad &L n^{\mathrm{d}}_{t}+\frac{1}{2}\sum_{j\in\mathcal{J}}k_{u,j,t}\le L n^{\mathrm{b}},\\
&\Ex\big[|\xi_{u,b,i}|^2\big]\le 1,\\
&\{k_{u,j,t}\}_{j\in\mathcal{J}}=\kappa\big(\boldsymbol{\Upsilon}_{t-1},\{\mathbf{p}_{u,j,t}\}_{j\in\mathcal{J}},n^{\mathrm{d}}_{t}\big),\\
&W_t=\mathcal{F}(W_{t-1},\mathcal{Y}_t),\quad \boldsymbol{\Upsilon}_t=\mathcal{G}(W_t),
\end{aligned}
\end{equation}
where the expectation is over the scenes and the channels.

The main difficulty in solving $(\mathcal{P}_1)$ is that the rules $(\mathcal{F},\mathcal{G},\kappa)$ are functional variables without a parametric form, while each node takes the measurements without knowing the world-model prediction adopted as the decoding prior.
To determine the forms of the rules, the decoding distortion of the analog layer and the error probability of the fused decision are analyzed under the assumption of perfect channel estimation.

\subsection{Analog-Layer Distortion With World-Model Prior}\label{subsec:thm1}
\vspace{-0.25em}

The fusion center decodes the analog measurements with the predictive distribution of the world model as the prior, which is unknown to the nodes and thus serves as the decoder side information of Wyner--Ziv coding.
Consider a single token with the predictive distribution $\Nc(\hat{\mathbf{m}},\sigma_{\mathrm{p}}^2\mathbf{I}_d)$ of the token latent, where the noise variance of the $i$-th measurement is $1/(\gamma X_i)$ with the gain $X_i$ of the corresponding block.
The resulting MMSE distortion is given in Theorem~\ref{thm:wz}.

\begin{theorem}[\textbf{Analog Decoding Distortion With World-Model Prior}]\label{thm:wz}
Suppose that $\mathbf{z}\sim\Nc(\hat{\mathbf{m}},\sigma_{\mathrm{p}}^2\mathbf{I}_d)$ and $\mathbf{r}=\mathbf{A}\mathbf{z}+\mathbf{w}$, where $\mathbf{A}\in\mathbb{R}^{k\times d}$ satisfies $\mathbf{A}\mathbf{A}\T=\mathbf{I}_k$.
The gains in $\mathbf{X}=\diag(X_1,\dots,X_k)$ are independent of $\mathbf{z}$ and individually follow the exponential distribution with unit mean, where the measurements in the same block share a common gain.
Given $\mathbf{X}$, the noise terms $w_i\sim\Nc(0,1/(\gamma X_i))$ are mutually independent and independent of $\mathbf{z}$.
Then, the MMSE distortion of decoding $\mathbf{z}$ from $(\mathbf{r},\mathbf{X})$ is
\begin{equation}\label{eq:thm1}
\begin{aligned}
\Ex\big[\|\mathbf{z}-\Ex[\mathbf{z}\mid\mathbf{r},\mathbf{X}]\|^2\big]&=(d-k)\sigma_{\mathrm{p}}^2+k\bar{\sigma}_{\mathrm{r}}^2,\\
\bar{\sigma}_{\mathrm{r}}^2&=\frac{1}{\gamma}e^{1/(\gamma\sigma_{\mathrm{p}}^2)}E_1\!\left(\frac{1}{\gamma\sigma_{\mathrm{p}}^2}\right),
\end{aligned}
\end{equation}
where $E_1(x)=\int_x^{\infty}s^{-1}e^{-s}\rmd s$ is the exponential integral.
\end{theorem}

\IEEEproof
See Appendix~\ref{app:thm1}.
\endIEEEproof

Theorem~\ref{thm:wz} determines the fusion form of the analog layer.
Specifically, the MMSE decoding is a Gaussian update with the predictive distribution as the prior, which is expressed in the information form as
\begin{equation}\label{eq:infoform}
\begin{aligned}
\mathbf{J}&=\sigma_{\mathrm{p}}^{-2}\mathbf{I}_d+\gamma\mathbf{A}\T\mathbf{X}\mathbf{A},\quad
\mathbf{h}&=\sigma_{\mathrm{p}}^{-2}\hat{\mathbf{m}}+\gamma\mathbf{A}\T\mathbf{X}\mathbf{r},
\end{aligned}
\end{equation}
where the information matrix $\mathbf{J}$ is the inverse of the posterior covariance and $\Ex[\mathbf{z}\mid\mathbf{r},\mathbf{X}]=\mathbf{J}^{-1}\mathbf{h}$.
In~\eqref{eq:infoform}, the prior and the measurements are combined with the weights $\sigma_{\mathrm{p}}^{-2}$ and $\gamma X_i$, which corresponds to maximal-ratio combining~(MRC) and assigns a small weight to a deeply faded measurement.

It is observed from~\eqref{eq:thm1} that the first term is the sum of the predictive variances over the $d-k$ unmeasured directions, which is independent of the SNR and dominates the distortion for $k\ll d$.
Therefore, reducing the predictive variance is more effective than increasing the SNR.
Although the predictive variance is not directly observable, the NLL of a calibrated Gaussian prediction satisfies
\begin{equation}\label{eq:nllvar}
\Ex\big[-\ln\Nc(\mathbf{z};\hat{\mathbf{m}},\sigma_{\mathrm{p}}^2\mathbf{I}_d)\big]=\frac{d}{2}\ln\!\big(2\pi e\sigma_{\mathrm{p}}^2\big),
\end{equation}
which is computable from samples and increases with $\sigma_{\mathrm{p}}^2$.
Accordingly, we train the projection head and the predictor jointly by minimizing the predictive NLL, which follows the latent prediction paradigm of JEPA.

Since $\bar{\sigma}_{\mathrm{r}}^2$ is the distortion of each measured direction, an additional measurement reduces the distortion in~\eqref{eq:thm1} by
\begin{equation}\label{eq:rowgain}
\sigma_{\mathrm{p}}^2-\bar{\sigma}_{\mathrm{r}}^2=\Ex\!\left[\frac{\gamma\sigma_{\mathrm{p}}^4 X}{1+\gamma\sigma_{\mathrm{p}}^2 X}\right],
\end{equation}
which increases with $\sigma_{\mathrm{p}}^2$.
Thus, more measurements should be assigned to the positions with larger predictive variances.
Since the predictive variances are unknown to the stateless nodes, the allocation relies on the feedback metric specified in Section~\ref{subsec:thm2}.

\subsection{Error Probability of Multi-Node Multi-Frame Fusion}\label{subsec:thm2}
\vspace{-0.25em}

Since the fusion center receives the signals of the same voxel from multiple nodes over multiple frames, the fusion rule in $\mathcal{F}$ and the feedback metric in $\mathcal{G}$ depend on the error probability of the fused decision.
Consider the binary decision between two classes along the discriminant direction, where the projection of the voxel latent is $\vartheta\in\{-D/2,+D/2\}$ with equal probabilities and $D$ denotes the distance between the class means.
The world-model prediction provides a pseudo-observation $\hat{m}\sim\Nc(\vartheta,\sigma_{\mathrm{p}}^2)$, and the voxel receives $n$ measurements $r_i=\vartheta+w_i$ over different fading blocks with independent gains $X_1,\dots,X_n$ and $w_i\sim\Nc(0,1/(\gamma X_i))$.
In the information form, the fused statistics are expressed as
\begin{equation}\label{eq:hstat}
\begin{aligned}
J=\sigma_{\mathrm{p}}^{-2}+\gamma\sum_{i=1}^{n}X_i,\quad
h=\sigma_{\mathrm{p}}^{-2}\hat{m}+\gamma\sum_{i=1}^{n}X_i r_i,
\end{aligned}
\end{equation}
where the log-likelihood ratio~(LLR) between both classes equals $Dh$, and $\hat{\vartheta}=\frac{D}{2}\operatorname{sign}(h)$ is the maximum a posteriori~(MAP) decision with the error probability in Theorem~\ref{thm:pe}.

\begin{theorem}[\textbf{Error Probability of Fused Decision With World-Model Prior}]\label{thm:pe}
For the binary decision model in~\eqref{eq:hstat}, the error probability of the MAP decision is given by
\begin{equation}\label{eq:thm2}
P_{\mathrm{e}}=\frac{1}{\pi}\int_0^{\pi/2}\exp\!\left(-\frac{\rho_{\mathrm{p}}}{\sin^2\phi}\right)\!\left(\frac{\sin^2\phi}{\sin^2\phi+\rho_{\mathrm{m}}}\right)^{\!n}\rmd\phi,
\end{equation}
where $\rho_{\mathrm{p}}=D^2/(8\sigma_{\mathrm{p}}^2)$ and $\rho_{\mathrm{m}}=\gamma D^2/8$ denote the equivalent SNRs of the prior and of each measurement, respectively.
\end{theorem}

\IEEEproof
See Appendix~\ref{app:thm2}.
\endIEEEproof

Theorem~\ref{thm:pe} reveals the role of the world-model prior in the fusion.
In~\eqref{eq:thm2}, each measurement contributes the factor $\sin^2\phi/(\sin^2\phi+\rho_{\mathrm{m}})$ of a Rayleigh-faded MRC branch, whereas the prior contributes the factor $\exp(-\rho_{\mathrm{p}}/\sin^2\phi)$ of a branch with the constant SNR $\rho_{\mathrm{p}}$.
Therefore, the world-model prior is equivalent to a non-fading diversity branch.
Since the integrand of~\eqref{eq:thm2} increases with $\phi$, the value of the integrand at $\phi=\pi/2$ yields the upper bound
\begin{equation}\label{eq:pebound}
P_{\mathrm{e}}\le\frac{1}{2}e^{-\rho_{\mathrm{p}}}(1+\rho_{\mathrm{m}})^{-n},
\end{equation}
where each independent measurement provides one order of diversity.
Moreover, since $\exp(-\rho_{\mathrm{p}}/\sin^2\phi)\le e^{-\rho_{\mathrm{p}}}$ holds for $\phi\in(0,\pi/2]$, the prior reduces the error probability to at most $e^{-\rho_{\mathrm{p}}}$ times that without the prior at an arbitrary SNR.
In addition, letting $\gamma\to 0$ in~\eqref{eq:thm2} yields $\lim_{\gamma\to 0}P_{\mathrm{e}}=Q\big(D/(2\sigma_{\mathrm{p}})\big)$ with the Gaussian $Q$-function $Q(\cdot)$, which is the error probability attained by the prior alone.

Theorem~\ref{thm:pe} further determines the fusion rule for multiple nodes and frames.
Let $\mathcal{M}_{u,t}$ denote the set of measurements of node $u$ that fall into the voxel in frame $t$, and let $\Omega$ denote the variance of the process noise per frame along the direction.
The prior in~\eqref{eq:hstat} is formed by the previous statistics after the time update, to which the current measurements are added as
\begin{equation}\label{eq:recur}
\begin{aligned}
J_t&=\big(J_{t-1}^{-1}+\Omega\big)^{-1}+\gamma\sum_{u\in\mathcal{U}}\sum_{i\in\mathcal{M}_{u,t}}X_i,\\
h_t&=\big(1+\Omega J_{t-1}\big)^{-1}h_{t-1}+\gamma\sum_{u\in\mathcal{U}}\sum_{i\in\mathcal{M}_{u,t}}X_i r_i.
\end{aligned}
\end{equation}
Meanwhile, the digital decisions are conditionally independent given the class, and thus the LLRs of the decisions are added to $Dh_t$ in the same manner~\cite{chair1986optimal}.
Consequently, $\mathcal{F}$ adopts the recursion in~\eqref{eq:recur} for the analog measurements and accumulates the classwise decision counts as a sufficient statistic of the digital layer, where a link outage removes the terms of that node.

Furthermore,~\eqref{eq:thm2} characterizes the marginal gain of the measurements.
When one measurement is added to a position with $n$ measurements, the error probability is reduced by
\begin{equation}\label{eq:margin}
P_{\mathrm{e}}^{(n)}-P_{\mathrm{e}}^{(n+1)}=\frac{1}{\pi}\int_0^{\pi/2}\frac{\rho_{\mathrm{m}}\sin^{2n}\phi\,e^{-\rho_{\mathrm{p}}/\sin^2\phi}}{\big(\sin^2\phi+\rho_{\mathrm{m}}\big)^{n+1}}\,\rmd\phi,
\end{equation}
which decreases with both $n$ and $\rho_{\mathrm{p}}$.
Therefore, the measurements should be spread over the positions with weak priors.
Moreover, for a unit measurement vector $\mathbf{a}$ and the unit vector $\mathbf{e}$ of the discriminant direction, the equivalent SNR of the measurement becomes
\begin{equation}\label{eq:rhodir}
\rho_{\mathrm{m}}(\mathbf{a})=\big(\mathbf{a}\T\mathbf{e}\big)^2\frac{\gamma D^2}{8},
\end{equation}
which vanishes for $\mathbf{a}$ orthogonal to $\mathbf{e}$.
Thus, the measurement vectors are first drawn from the discriminant subspace spanned by the class-mean differences.

Finally, Theorem~\ref{thm:pe} specifies the feedback metric.
Given the fused statistic $h$, the posterior error probability of the MAP decision is expressed as
\begin{equation}\label{eq:posterr}
\delta=\Pr\big\{\hat{\vartheta}\ne\vartheta\mid h\big\}=\frac{1}{1+e^{D|h|}},
\end{equation}
which satisfies $\Ex[\delta]=P_{\mathrm{e}}$ and thus represents the realization of~\eqref{eq:thm2} under the current observations.
Accordingly, the posterior error probability of each voxel is adopted as the downlink feedback $\boldsymbol{\Upsilon}_t$, based on which each node allocates more measurements to the positions with higher posterior error probabilities and transmits the corresponding decisions first.

With the above analysis, $\mathcal{F}$ reduces to the closed-form updates in~\eqref{eq:infoform} and~\eqref{eq:recur}, while $\mathcal{G}$ and $\kappa$ are specified by the posterior error probability in~\eqref{eq:posterr} under the budget in~\eqref{eq:budget}.
Since the scene statistics required by the updates admit no analytical model, the projection head $\boldsymbol{\theta}$ is learned from data together with a JEPA predictor $\boldsymbol{\psi}$ and semantic decision parameters $\boldsymbol{\omega}$.
Accordingly, $(\mathcal{P}_1)$ is transformed into
\begin{equation}\label{eq:P2}
\begin{aligned}
(\mathcal{P}_2):\ \min_{\boldsymbol{\theta},\,\boldsymbol{\psi},\,\boldsymbol{\omega}}\quad &\Ex\big[\mathcal{L}_{\mathrm{task}}+\beta_{\mathrm{J}}\mathcal{L}_{\mathrm{JEPA}}\big]\\
\mathrm{s.t.}\quad &\mathbf{z}_{u,j,t}\sim\Nc(\mathbf{0},\mathbf{I}_d),
\end{aligned}
\end{equation}
where $\mathcal{L}_{\mathrm{task}}$ denotes a differentiable surrogate of $\mathcal{Q}$ and $\mathcal{L}_{\mathrm{JEPA}}$ denotes the predictive NLL with the weight $\beta_{\mathrm{J}}>0$.
The constraint in~\eqref{eq:P2} normalizes the average power of the complex symbols to unity, which satisfies the power constraint in~\eqref{eq:P1} and prevents the latents from collapsing to a constant.

\begin{figure*}[!t]
\centering
\includegraphics[width=0.92\textwidth]{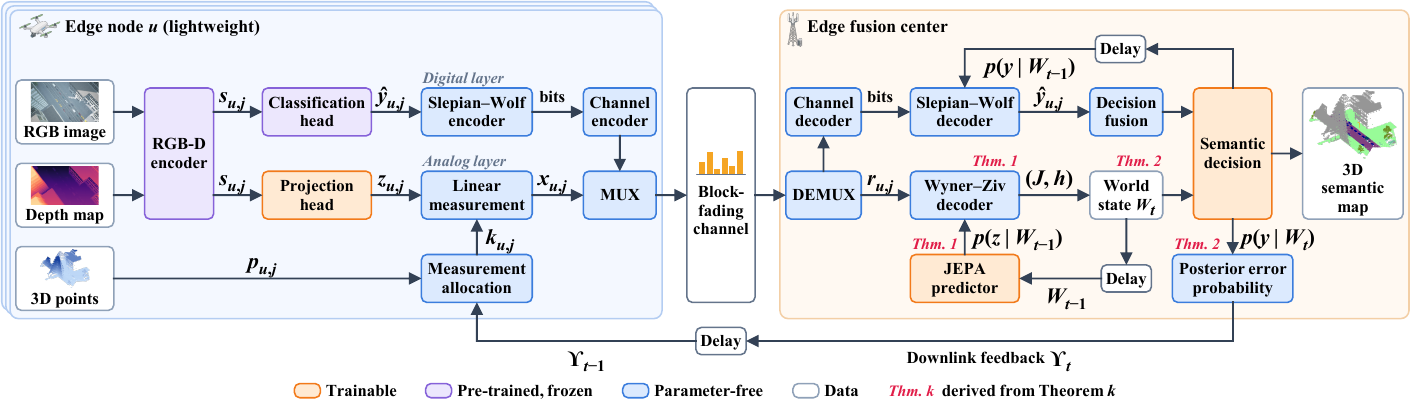}
\vspace{-0.4em}
\caption{Architecture of the proposed multi-node HDA SemCom framework with the 3D JEPA world model at the edge fusion center.}
\label{architecture}
\vspace{-0.8em}
\end{figure*}
\section{Probabilistic 3D JEPA World Model Design and Learning Algorithm}\label{sec:method}
\vspace{-0.25em}

Based on the above analysis, we present the overall architecture of our design in Fig.~\ref{architecture}, where the frame index $t$ is omitted from the token variables.
At each node, the classification head and the projection head output the decisions $\hat{y}_{u,j}$ and the latents $\mathbf{z}_{u,j}$ from the token features $\mathbf{s}_{u,j}$ of the RGB-D encoder, respectively.
The decisions pass through the Slepian--Wolf encoder and the channel encoder in the digital layer, while the linear measurements $\mathbf{x}_{u,j}$ are taken in the analog layer with the numbers $k_{u,j}$ allocated from the 3D points $\mathbf{p}_{u,j}$ and the delayed feedback $\boldsymbol{\Upsilon}_{t-1}$.
At the fusion center, the Wyner--Ziv decoder combines the received measurements $\mathbf{r}_{u,j}$ with the predictive distribution $p(\mathbf{z}\mid W_{t-1})$ of the JEPA predictor into the statistics $(\mathbf{J},\mathbf{h})$, which update the world state $W_t$.
Meanwhile, the Slepian--Wolf decoder recovers the decisions with the delayed class posterior $p(y\mid W_{t-1})$ as the side information before the decision fusion.
Finally, the semantic decision module outputs the 3D semantic map and the class posterior $p(y\mid W_t)$, from which the posterior error probability is fed back as $\boldsymbol{\Upsilon}_t$.

\subsection{Measurement Design and Decision Coding at Nodes}\label{subsec:node_enc}
\vspace{-0.25em}

\begin{figure}[!t]
\centering
\includegraphics[width=0.9\columnwidth]{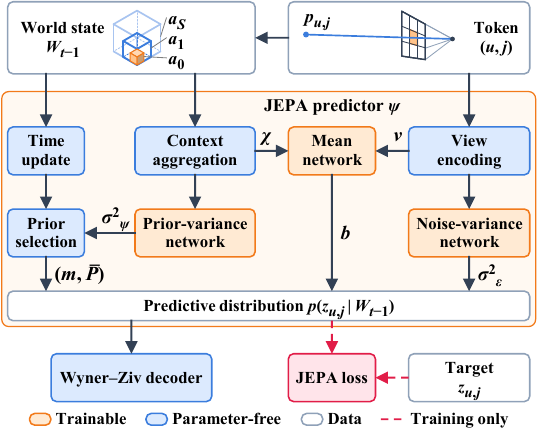}
\vspace{-0.4em}
\caption{Structure of the JEPA predictor with the multi-scale 3D context of the world state.}
\label{jepa_flow}
\vspace{-0.6em}
\end{figure}

At each node, we construct the measurement matrix from the class means $\{\boldsymbol{\mu}_c\}$ of the Gaussian class model in the semantic decision module, which are delivered to the nodes with the model parameters at deployment.
Let $\mathbf{e}_1,\dots,\mathbf{e}_d$ denote the right singular vectors of $\boldsymbol{\Phi}=[\boldsymbol{\mu}_1-\bar{\boldsymbol{\mu}},\dots,\boldsymbol{\mu}_C-\bar{\boldsymbol{\mu}}]\T$ in the descending order of the singular values, where $\bar{\boldsymbol{\mu}}$ is the average of the class means and $d_0=\operatorname{rank}(\boldsymbol{\Phi})$ is the dimension of the discriminant subspace.
According to~\eqref{eq:rhodir}, a measurement vector orthogonal to the discriminant subspace provides no equivalent SNR for the semantic decision, while Theorem~\ref{thm:wz} holds for orthonormal measurement vectors.
Therefore, we design $\mathbf{A}_{u,j,t}$ as the first $k_{u,j,t}$ rows of a $K\times d$ matrix with orthonormal rows, where the rows within the discriminant subspace are placed first.
Specifically, the first $k_0\le d_0$ rows are fixed as $\mathbf{e}_1,\dots,\mathbf{e}_{k_0}$, and rows $k_0+1$ to $d_0$ are obtained by an orthogonal rotation of $[\mathbf{e}_{k_0+1},\dots,\mathbf{e}_{d_0}]$ that varies with the token and the frame to cover the entire discriminant subspace.
The remaining $K-d_0$ rows are taken from an orthonormal basis of $\operatorname{span}\{\mathbf{e}_{d_0+1},\dots,\mathbf{e}_d\}$.

Subsequently, we allocate the measurements according to the quantized posterior error probabilities in $\boldsymbol{\Upsilon}_{t-1}$, where $\bar{\delta}_{u,j,t}$ denotes the error level at the 3D point of token $j$ and a high level corresponds to a weak prior.
To balance the distortion reduction in~\eqref{eq:rowgain} and the diminishing gain in~\eqref{eq:margin}, each node maximizes the weighted logarithmic utility $\sum_{j\in\mathcal{J}}\bar{\delta}_{u,j,t}\ln k_{u,j,t}$ subject to~\eqref{eq:budget}, which yields the continuous solution $k_{u,j,t}=\bar{\delta}_{u,j,t}/\tau_{u,t}$ proportional to the error level.
After rounding under the maximum $K$, the number of measurements is given by
\begin{equation}\label{eq:alloc}
k_{u,j,t}=\min\!\left\{K,\,\left\lfloor\frac{\bar{\delta}_{u,j,t}}{\tau_{u,t}}+\zeta_{u,j,t}\right\rfloor\right\},
\end{equation}
where $\tau_{u,t}$ satisfies the budget in~\eqref{eq:budget}, and $\zeta_{u,j,t}\in[0,1)$ is a pseudo-random rounding offset known to both ends.

Finally, we sort the decisions in the descending order of the error level before Slepian--Wolf coding, which guarantees that the decisions with weak priors are delivered first under an insufficient capacity.
Specifically, the binary representations of the decisions are multiplied by the parity-check matrix of a rate-adaptive low-density parity-check~(LDPC) code~\cite{varodayan2006rate} to form the syndrome, which requires no side information at the node.
The syndrome bits are transmitted incrementally over the fading blocks and decoded with the world-model posterior at the fusion center, and thus the number of transmitted bits adapts to the accuracy of the side information.

\subsection{World State and Probabilistic JEPA Predictor}\label{subsec:jepa}
\vspace{-0.25em}

As depicted in Fig.~\ref{jepa_flow}, we design a probabilistic JEPA predictor to output the predictive distribution of each token latent from the world state $W_{t-1}$, which serves as the prior of the Wyner--Ziv decoder and is evaluated against the target latent in the JEPA loss.

Specifically, the world state $W_t$ stores the Gaussian posterior $\Nc(\mathbf{m}_{v,t},\mathbf{P}_{v,t})$ of the latent vector $\bar{\mathbf{z}}_{v,t}$ of each voxel, the decision counts $\boldsymbol{\eta}_{v,t}\in\mathbb{R}^{C}_{\ge 0}$, and the class posterior $p(y_{v,t}\mid W_t)$.
In addition, $W_t$ stores the information-form statistics $(\mathbf{J}^{(\ell)}_{g,t},\mathbf{h}^{(\ell)}_{g,t})$ of each cell $g$ at scale $\ell\in\{0,1,\dots,S\}$, where the cells at scale $\ell$ have edge length $a_\ell$ with $a_0<a_1<\dots<a_S$ and coincide with the voxels for $\ell=0$.
Each latent vector is modeled as
\begin{equation}\label{eq:tokmodel}
\mathbf{z}_{u,j,t}=\bar{\mathbf{z}}_{v,t}+\mathbf{b}_{u,j,t}+\boldsymbol{\varepsilon}_{u,j,t},
\end{equation}
where $\mathbf{b}_{u,j,t}=\mathbf{b}_{\boldsymbol{\psi}}(\boldsymbol{\chi}_{v,t-1},\boldsymbol{\nu}_{u,j,t})$ is the mean offset output by the mean network, and the observation noise $\boldsymbol{\varepsilon}_{u,j,t}\sim\Nc\big(\mathbf{0},\diag(\boldsymbol{\sigma}^2_{\varepsilon}(\boldsymbol{\nu}_{u,j,t}))\big)$ has the variance output by the noise-variance network.
Herein, the view encoding forms the view code $\boldsymbol{\nu}_{u,j,t}$ from the viewing direction and the logarithmic distance of the token.
Moreover, the context aggregation forms the multi-scale 3D context $\boldsymbol{\chi}_{v,t-1}$ by concatenating the mean and the log-variance of the voxel posterior with those of the enclosing cells obtained from $(\mathbf{J}^{(\ell)}_{g,t-1},\mathbf{h}^{(\ell)}_{g,t-1})$ under the prior $\Nc(\mathbf{0},\mathbf{I}_d)$, together with the height features of the vertical column and the number of observations.
In the sense of JEPA, the 3D context acts as the context representation and the latent transmitted by the node acts as the target representation.
Therefore, the predictive distribution is $\mathbf{z}_{u,j,t}\mid W_{t-1}\sim\Nc(\hat{\mathbf{m}}_{u,j,t},\hat{\mathbf{P}}_{u,j,t})$ with
\begin{equation}\label{eq:predmp}
\begin{aligned}
\hat{\mathbf{m}}_{u,j,t}&=\mathbf{m}_{v,t-1}+\mathbf{b}_{u,j,t},\\
\hat{\mathbf{P}}_{u,j,t}&=\bar{\mathbf{P}}_{v,t-1}+\diag\big(\boldsymbol{\sigma}^2_{\varepsilon}(\boldsymbol{\nu}_{u,j,t})\big),
\end{aligned}
\end{equation}
which generalizes $\hat{\mathbf{m}}$ and $\sigma_{\mathrm{p}}^2\mathbf{I}_d$ in Theorem~\ref{thm:wz}.
In~\eqref{eq:predmp}, the prior covariance of the voxel is selected as
\begin{equation}\label{eq:pbar}
\bar{\mathbf{P}}_{v,t-1}=\begin{cases}
\mathbf{P}_{v,t-1}+(t-t_v)\boldsymbol{\Omega}, & v\in\mathcal{V}_{t-1},\\[2pt]
\diag\big(\boldsymbol{\sigma}^2_{\boldsymbol{\psi}}(\boldsymbol{\chi}_{v,t-1})\big), & v\notin\mathcal{V}_{t-1},
\end{cases}
\end{equation}
where $\mathcal{V}_{t-1}$ denotes the set of voxels observed before frame $t$ and $t_v$ denotes the frame of the last observation.
For an observed voxel, the time update adds the diagonal covariance $\boldsymbol{\Omega}$ of the process noise per frame, whereas the prior-variance network outputs $\boldsymbol{\sigma}^2_{\boldsymbol{\psi}}$ for an unobserved voxel with the prior mean $\mathbf{0}$.
According to~\eqref{eq:nllvar}, we define the JEPA loss by the predictive NLL per dimension without the constant term as
\begin{equation}\label{eq:jepa}
\begin{aligned}
&\mathcal{L}_{\mathrm{JEPA}}={}\frac{1}{2d|\mathcal{T}_t|}\sum_{(u,j)\in\mathcal{T}_t}\Big[\ln\det\hat{\mathbf{P}}_{u,j,t}\\
&+\big(\mathbf{z}_{u,j,t}-\hat{\mathbf{m}}_{u,j,t}\big)\T\hat{\mathbf{P}}^{-1}_{u,j,t}\big(\mathbf{z}_{u,j,t}-\hat{\mathbf{m}}_{u,j,t}\big)\Big],
\end{aligned}
\end{equation}
where $\mathcal{T}_t$ is the set of tokens with valid depth in frame $t$.

\subsection{Decoding With Side Information and State Update}\label{subsec:decoding}
\vspace{-0.25em}

For the analog layer, we realize the Wyner--Ziv encoding by the linear measurement in~\eqref{eq:meas}, and the decoder performs the MMSE estimation with the predictive distribution as the prior.
Specifically, substituting~\eqref{eq:tokmodel} into~\eqref{eq:rx} shows that the measurements are linear observations of the voxel latent with the noise covariance
\begin{equation}\label{eq:R}
\boldsymbol{\Sigma}^{\mathrm{r}}_{u,j,t}=\mathbf{A}_{u,j,t}\diag\big(\boldsymbol{\sigma}^2_{\varepsilon}(\boldsymbol{\nu}_{u,j,t})\big)\mathbf{A}_{u,j,t}\T+\boldsymbol{\Sigma}^{\mathrm{w}}_{u,j,t}.
\end{equation}
Let $\mathcal{T}_{v,t}$ denote the set of tokens that fall into voxel $v$ in frame $t$, and let $\boldsymbol{\Gamma}_{u,j,t}=\mathbf{A}_{u,j,t}\T(\boldsymbol{\Sigma}^{\mathrm{r}}_{u,j,t})^{-1}$ and $\bar{\mathbf{r}}_{u,j,t}=\mathbf{r}_{u,j,t}-\mathbf{A}_{u,j,t}\mathbf{b}_{u,j,t}$.
For each voxel with nonempty $\mathcal{T}_{v,t}$, the posterior is updated in the information form of~\eqref{eq:infoform} as
\begin{equation}\label{eq:wz}
\begin{aligned}
\mathbf{P}_{v,t}^{-1}&=\bar{\mathbf{P}}_{v,t-1}^{-1}+\sum_{(u,j)\in\mathcal{T}_{v,t}}\boldsymbol{\Gamma}_{u,j,t}\mathbf{A}_{u,j,t},\\
\mathbf{P}_{v,t}^{-1}\mathbf{m}_{v,t}&=\bar{\mathbf{P}}_{v,t-1}^{-1}\mathbf{m}_{v,t-1}+\sum_{(u,j)\in\mathcal{T}_{v,t}}\boldsymbol{\Gamma}_{u,j,t}\bar{\mathbf{r}}_{u,j,t},
\end{aligned}
\end{equation}
while the other voxels retain the previous posteriors.
Meanwhile, the measurements are accumulated in the cells of all scales.
Let $\mathcal{T}^{(\ell)}_{g,t}$ denote the set of tokens that fall into cell $g$ at scale $\ell$, and let the diagonal matrix $\boldsymbol{\Sigma}_\ell$ denote the variance of the token latents around the common component within the cell.
With $\boldsymbol{\Gamma}^{(\ell)}_{u,j,t}=\mathbf{A}_{u,j,t}\T(\boldsymbol{\Sigma}^{\mathrm{r}}_{u,j,t}+\mathbf{A}_{u,j,t}\boldsymbol{\Sigma}_\ell\mathbf{A}_{u,j,t}\T)^{-1}$, the statistics of each cell are updated as
\begin{equation}\label{eq:cellstat}
\begin{aligned}
\mathbf{J}^{(\ell)}_{g,t}&=\mathbf{J}^{(\ell)}_{g,t-1}+\sum_{(u,j)\in\mathcal{T}^{(\ell)}_{g,t}}\boldsymbol{\Gamma}^{(\ell)}_{u,j,t}\mathbf{A}_{u,j,t},\\
\mathbf{h}^{(\ell)}_{g,t}&=\mathbf{h}^{(\ell)}_{g,t-1}+\sum_{(u,j)\in\mathcal{T}^{(\ell)}_{g,t}}\boldsymbol{\Gamma}^{(\ell)}_{u,j,t}\mathbf{r}_{u,j,t}.
\end{aligned}
\end{equation}

For the digital layer, let $\hat{y}^{\mathrm{left}}_{u,j,t}$ and $\hat{y}^{\mathrm{up}}_{u,j,t}$ denote the decisions of the left and upper neighbors of token $j$, which are regarded as unknown unless delivered before token $j$.
We model the side-information distribution of the decision as
\begin{equation}\label{eq:swq}
\begin{aligned}
p^{\mathrm{sw}}_{u,j,t}(y)\propto{}&p_{\mathrm{ctx}}\big(y\mid\hat{y}^{\mathrm{left}}_{u,j,t},\hat{y}^{\mathrm{up}}_{u,j,t}\big)\\
&\times\left[(1-\epsilon_{0})p(y_{v,t-1}=y\mid W_{t-1})+\frac{\epsilon_{0}}{C}\right],
\end{aligned}
\end{equation}
where $p_{\mathrm{ctx}}$ denotes the context model counted from the training data, and $\epsilon_{0}\in(0,1)$ denotes the mixing weight of the uniform distribution.
With the received syndrome bits and $p^{\mathrm{sw}}_{u,j,t}$, the decisions are recovered by belief propagation~\cite{varodayan2006rate}, where the rate-adaptive code length of a decision is
\begin{equation}\label{eq:swlen}
H_{u,j,t}=-(1+\epsilon_{\mathrm{sw}})\log_2p^{\mathrm{sw}}_{u,j,t}(\hat{y}_{u,j,t})
\end{equation}
with the overhead $\epsilon_{\mathrm{sw}}$ of a practical code.
It is seen from~\eqref{eq:swlen} that a decision consistent with the world-model posterior requires a short code.
With $H_t=\max_u\sum_j H_{u,j,t}$ predicted from the previous frames, the expected fraction of the decisions delivered at rate $R$ is given by
\begin{equation}\label{eq:phi}
\Psi_t(R)=\min\!\left\{1,\frac{n^{\mathrm{b}}LR}{H_t}\right\}e^{-(2^R-1)G/\gamma},
\end{equation}
where the first factor is the fraction of the transmitted decisions and the second factor is the decoding probability of a block obtained from~\eqref{eq:outage}.
Then, the rate is selected as
\begin{equation}\label{eq:rate}
R_{t}=\max\!\left\{R^{\mathrm{LA}},\,\arg\max_{R\in\mathcal{R}}\Psi_t(R)\right\},
\end{equation}
where $\mathcal{R}$ denotes the set of candidate rates, and $R^{\mathrm{LA}}$ denotes the maximum rate that is correctly decoded when the block gain exceeds the $\epsilon_{\mathrm{LA}}$-quantile.
Accordingly, the digital layer occupies $n^{\mathrm{d}}_{t}\le n^{\mathrm{b}}$ blocks until all decisions are sent.

Finally, the delivered decisions are fused over nodes and frames through the classwise decision counts, which form a sufficient statistic as indicated in Section~\ref{subsec:thm2}.
Since the vehicles and pedestrians are moving, the class of a voxel is modeled as a Markov chain with the probability $\varpi_c$ that class $c$ remains unchanged between adjacent frames.
Accordingly, the counts are updated with the forgetting factor $\varpi_c$ as
\begin{equation}\label{eq:votedecay}
\eta_{v,t}(c)=\varpi_c^{\,t-t'_v}\eta_{v,t'_v}(c)+\sum_{(u,j)\in\mathcal{T}_{v,t}\cap\mathcal{D}_t}\ind\{\hat{y}_{u,j,t}=c\},
\end{equation}
where $\eta_{v,t}(c)$ is the count of class $c$ and $t'_v$ denotes the frame of the last update, while $\varpi_c$ is estimated from the training data by maximum likelihood.

\subsection{Semantic Decision and Error Probability Feedback}\label{subsec:decision}
\vspace{-0.25em}

\begin{figure*}[!t]
\vspace{-0.4em}
\begin{equation}\label{eq:evid}
\ln Z_c(\mathbf{J},\mathbf{h})=-\frac{d}{2}\ln\sigma_c^2-\frac{\|\boldsymbol{\mu}_c\|^2}{2\sigma_c^2}-\frac{1}{2}\sum_{i=1}^{d}\ln\!\left(\sigma_c^{-2}+\lambda_i\right)+\frac{1}{2}\sum_{i=1}^{d}\frac{\left(\mathbf{q}_i\T\mathbf{h}+\sigma_c^{-2}\mathbf{q}_i\T\boldsymbol{\mu}_c\right)^2}{\sigma_c^{-2}+\lambda_i}.
\end{equation}
\begin{equation}\label{eq:readout}
\Xi_{u,j,t}(c)=\ln p_0(c)+\ln Z_c\!\left(\mathbf{J}^{(0)}_{v,t},\mathbf{h}^{(0)}_{v,t}\right)+\ind\{(u,j)\in\mathcal{D}_t\}\Lambda_{c,\hat{y}_{u,j,t}}+\big[\boldsymbol{\Delta}_{u,j,t}\big]_c.
\end{equation}
\vspace{-0.3em}
\hrulefill
\vspace{-0.7em}
\end{figure*}
In the semantic decision, we model the cell latent $\tilde{\mathbf{z}}_g$ at scale $\ell$ as the common component of the token latents within the cell with the Gaussian class model $\tilde{\mathbf{z}}_g\mid y=c\sim\Nc(\boldsymbol{\mu}_c,\sigma_c^2\mathbf{I}_d)$, where~\eqref{eq:cellstat} regards the measurements within the cell as linear observations of $\tilde{\mathbf{z}}_g$.
Let $(\mathbf{J},\mathbf{h})$ denote the statistics of a cell with the eigendecomposition $\mathbf{J}=\sum_{i=1}^{d}\lambda_i\mathbf{q}_i\mathbf{q}_i\T$, where the likelihood of all measurements is proportional to $\exp(\mathbf{h}\T\tilde{\mathbf{z}}_g-\frac{1}{2}\tilde{\mathbf{z}}_g\T\mathbf{J}\tilde{\mathbf{z}}_g)$.
The log-marginal likelihood of class $c$ in~\eqref{eq:evid} is then obtained by multiplying the likelihood by the class model and integrating along each eigenvector of $\mathbf{J}$.
Notably,~\eqref{eq:evid} remains valid for a rank-deficient $\mathbf{J}$ and thus applies to a cell with few measurements.
On this basis, we construct the class log-odds of token $(u,j)$ as~\eqref{eq:readout}.
Herein, $p_0(c)$ and $\Lambda_{c,c'}$ denote the prior probability of class $c$ and the log-likelihood of decision $c'$ under class $c$, respectively.
Moreover, $\boldsymbol{\Delta}_{u,j,t}\in\mathbb{R}^{C}$ denotes the residual output by a small multilayer perceptron~(MLP), where the input consists of the posterior mean of the latent and the normalized innovation of the measurements.
The input further includes the 3D context, the view code, the class marginal likelihoods at all scales, and the decision counts $\boldsymbol{\eta}_{v,t}$.
The class posterior $p(y_{v,t}\mid W_t)$ of a voxel takes the average of $\operatorname{softmax}(\Xi_{u,j,t})$ over the tokens in $\mathcal{T}_{v,t}$, while the unobserved voxels retain the previous posteriors.
Moreover, the semantic decision of an observed voxel is
\begin{equation}\label{eq:mapdec}
\hat{y}_{v,t}=\arg\max_{c\in\mathcal{C}}\sum_{(u,j)\in\mathcal{T}_{v,t}}\Xi_{u,j,t}(c).
\end{equation}

According to~\eqref{eq:posterr}, the feedback metric is the error probability of the MAP decision under the class posterior as
\begin{equation}\label{eq:demand}
\delta_{v,t}=1-\max_{c\in\mathcal{C}}\,p(y_{v,t}=c\mid W_t).
\end{equation}
The feedback is organized in the cells at scale $\ell^\star$, where the posterior error probability of cell $g$ takes the maximum of $\delta_{v,t}$ over the observed voxels and is set to $1$ for a cell without observed voxels.
After being clipped to $[\delta_{\min},1]$, the probability is quantized into $L_{\mathrm{q}}$ logarithmically spaced levels, which yields the error level $\bar{\delta}_{g,t}$ and constitutes $\boldsymbol{\Upsilon}_t=\{\bar{\delta}_{g,t}\}_g$.
Since each node stores the latest levels, the fusion center broadcasts the cells with changed levels.

\subsection{Training Objective and Algorithm}\label{subsec:training}
\vspace{-0.25em}

\begin{algorithm}[!t]
\caption{Training of the 3D JEPA World Model}\label{alg:train}
\vspace{-0.1em}
\begin{algorithmic}[1]
\Require Training clips, node encoder, training SNR $\gamma$, window lengths $(T_{\mathrm{w}},T_{\mathrm{g}})$, weights $(\beta_{\mathrm{Lov}},\beta_{\mathrm{J}},\beta_{\mathrm{S}})$
\Ensure Trained parameters $(\boldsymbol{\theta},\boldsymbol{\psi},\boldsymbol{\omega})$
\State Initialize $(\boldsymbol{\theta},\boldsymbol{\psi},\boldsymbol{\omega})$
\While{not converged}
    \State Sample a window of $T_{\mathrm{w}}+T_{\mathrm{g}}$ frames and set $W_0$ empty
    \For{$t=1,\dots,T_{\mathrm{w}}+T_{\mathrm{g}}$}
        \State $\triangleright$ \emph{Encoding and HDA transmission at nodes}
        \State Obtain $\hat{y}_{u,j,t}$ and $\mathbf{z}_{u,j,t}$ by~\eqref{eq:dec} and~\eqref{eq:latent}
        \State Calculate $H_{u,j,t}$, $R_t$, and $n^{\mathrm{d}}_{t}$ by~\eqref{eq:swlen}--\eqref{eq:rate}
        \State Allocate $k_{u,j,t}$ by~\eqref{eq:alloc} and form $\mathbf{x}_{u,j,t}$ by~\eqref{eq:meas}
        \State $\triangleright$ \emph{Reception and decoding at fusion center}
        \State Obtain $\mathcal{D}_t$ and $\mathbf{r}_{u,j,t}$ by~\eqref{eq:outage} and~\eqref{eq:rx}
        \State Predict $\hat{\mathbf{m}}_{u,j,t}$ and $\hat{\mathbf{P}}_{u,j,t}$ by~\eqref{eq:predmp} and~\eqref{eq:pbar}
        \State Update $W_t$ by~\eqref{eq:wz},~\eqref{eq:cellstat}, and~\eqref{eq:votedecay}
        \State $\triangleright$ \emph{Semantic decision and feedback}
        \State Obtain $\hat{y}_{v,t}$ by~\eqref{eq:evid}--\eqref{eq:mapdec} and $\boldsymbol{\Upsilon}_t$ by~\eqref{eq:demand}
        \State Accumulate the loss $\mathcal{L}$ in~\eqref{eq:loss} if $t>T_{\mathrm{w}}$
    \EndFor
    \State Update $(\boldsymbol{\theta},\boldsymbol{\psi},\boldsymbol{\omega})$ by gradient descent
\EndWhile
\end{algorithmic}
\vspace{-0.2em}
\end{algorithm}
The trainable parameters are the projection head $\boldsymbol{\theta}$, the JEPA predictor $\boldsymbol{\psi}$, and the semantic decision parameters $\boldsymbol{\omega}$.
Specifically, $\boldsymbol{\psi}$ contains the three networks in Fig.~\ref{jepa_flow}, $\boldsymbol{\Omega}$, and $\{\boldsymbol{\Sigma}_\ell\}$, while $\boldsymbol{\omega}$ contains the class model $\{\boldsymbol{\mu}_c,\sigma_c,p_0(c)\}$, $\{\Lambda_{c,c'}\}$, and the residual MLP.
The task loss in~\eqref{eq:P2} combines the cross-entropy and the Lov\'{a}sz-softmax loss~\cite{berman2018lovasz} on the class log-odds as $\mathcal{L}_{\mathrm{task}}=\mathcal{L}_{\mathrm{CE}}+\beta_{\mathrm{Lov}}\mathcal{L}_{\mathrm{Lov}}$.
The Gaussian constraint is imposed by the sketched isotropic Gaussian regularization~(SIGReg) $\mathcal{L}_{\mathrm{SIG}}$~\cite{balestriero2025lejepa}, which measures the distance between the empirical characteristic function of the latents projected onto $M_{\mathrm{S}}$ random directions and that of the standard Gaussian distribution.
The total loss is
\begin{equation}\label{eq:loss}
\mathcal{L}=\mathcal{L}_{\mathrm{CE}}+\beta_{\mathrm{Lov}}\mathcal{L}_{\mathrm{Lov}}+\beta_{\mathrm{J}}\mathcal{L}_{\mathrm{JEPA}}+\beta_{\mathrm{S}}\mathcal{L}_{\mathrm{SIG}},
\end{equation}
where $\beta_{\mathrm{Lov}}$ and $\beta_{\mathrm{S}}$ denote the loss weights.

Since the state update and the class marginal likelihood are closed-form differentiable operations, the gradient of the task loss propagates to all parameters through~\eqref{eq:readout} and the world state, whereas the measurement allocation and the decision coding are excluded from differentiation.
As summarized in Algorithm~\ref{alg:train}, each training window of $T_{\mathrm{w}}+T_{\mathrm{g}}$ consecutive frames starts from an empty world state, where the first $T_{\mathrm{w}}$ frames accumulate the world state and the last $T_{\mathrm{g}}$ frames calculate~\eqref{eq:loss}.
Owing to the recursive update, the complexity of the fusion center in each frame is linear in the number of tokens and independent of the number of frames.

\section{Numerical and Simulation Results}\label{sec:sim}
\vspace{-0.25em}

In this section, we verify the derived theorems by Monte Carlo simulations and evaluate the proposed framework on three multi-node datasets.

\subsection{Simulation Settings}\label{subsec:sim_settings}
\vspace{-0.25em}

\begin{figure*}[!t]
\centering
\subfloat[MSE along a measured direction.]{\includegraphics[width=0.32\textwidth]{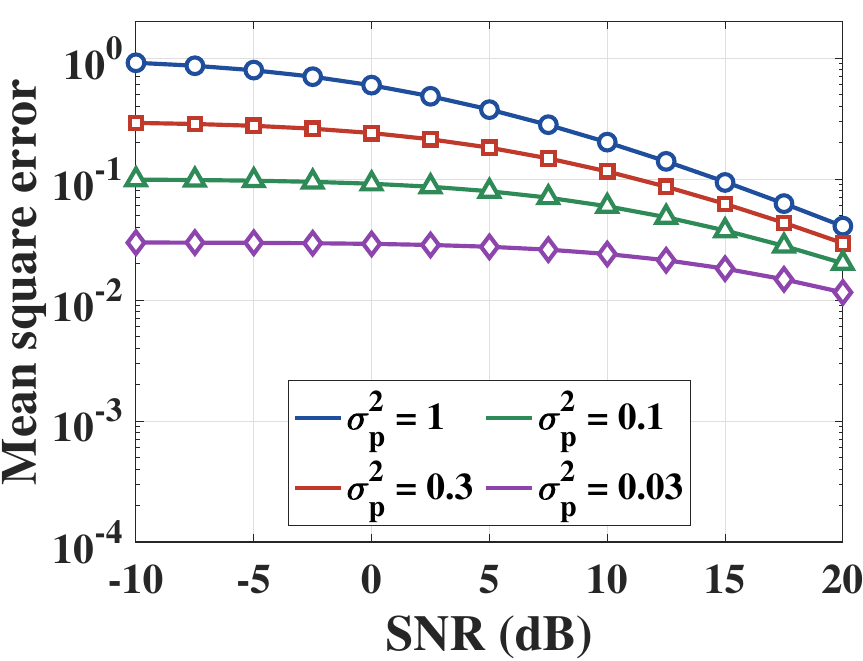}\label{thm_a}}\hfill
\subfloat[Error probability versus the SNR.]{\includegraphics[width=0.32\textwidth]{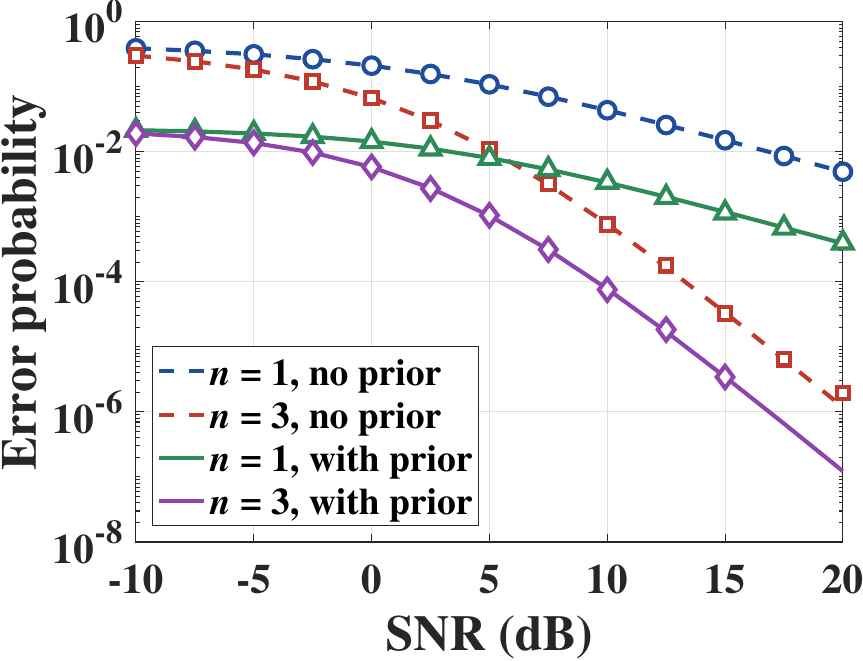}\label{thm_b}}\hfill
\subfloat[Error probability at $0$~dB.]{\includegraphics[width=0.32\textwidth]{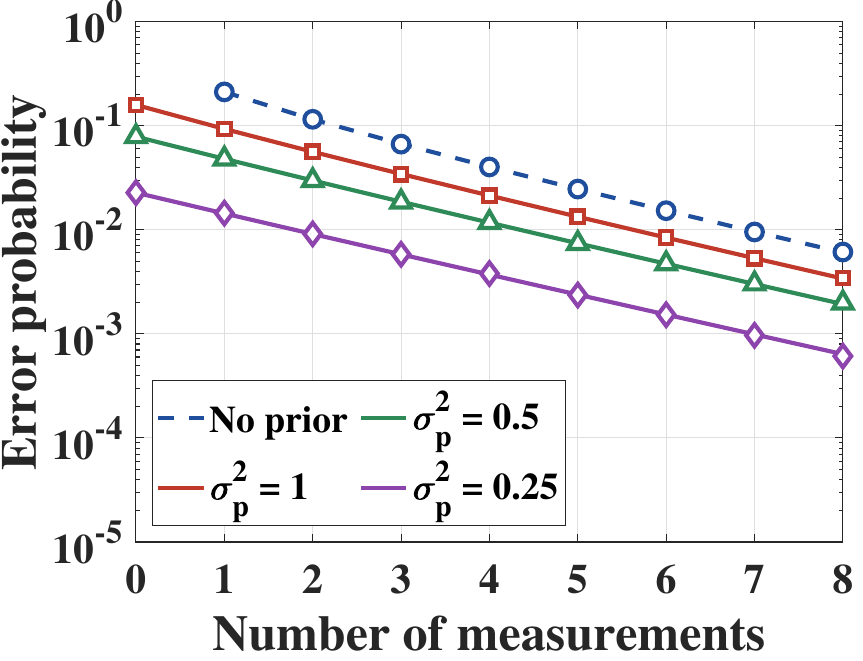}\label{thm_c}}
\vspace{-0.3em}
\caption{Monte Carlo verification of Theorems~\ref{thm:wz} and~\ref{thm:pe} under Rayleigh block fading.}
\label{thm_verify}
\vspace{-0.8em}
\end{figure*}
\subsubsection{Datasets}
The simulations are conducted on the three multi-node RGB-D datasets in Table~\ref{tab:param} with a resolution of $384\times 640$ and ten semantic classes, where the districts of the evaluation clips are excluded from the training clips.
V2X-Sim~2.0~\cite{li2022v2xsim} is built on CARLA, where the camera of the roadside unit~(RSU) and the front cameras of two vehicles serve as three nodes.
The close-range multi-UAV dataset is captured by three UAVs with oblique cameras over urban blocks.
Moreover, we construct the wide-area multi-UAV dataset in AirSim with five synchronized UAVs at altitudes of $74$ to $78$~m, where the first three UAVs gaze at the center of the formation and the other UAVs extend the observed area.
The first three UAVs of the wide-area dataset are adopted unless otherwise stated.

\begin{table}[!t]
\centering
\caption{Datasets and Simulation Parameters}
\label{tab:param}
\vspace{-0.4em}
\setlength{\tabcolsep}{3pt}
\begin{tabular}{l>{\raggedright\arraybackslash}p{0.66\columnwidth}}
\hline
\textbf{Dataset} & \textbf{Nodes and Frames (Training/Evaluation)}\\
\hline
V2X-Sim 2.0 & RSU and 2 vehicles, 2000/500 frames\\
Close-range UAVs & 3 UAVs spaced 16--36~m, 4431/882 frames\\
Wide-area UAVs & 5 UAVs spaced 90--180~m, 2410/482 frames\\
\hline
\textbf{Parameter} & \textbf{Value}\\
\hline
Nodes and tokens & $U=3$, $N=96\times 160$ ($4\times 4$ pixels), $C=10$\\
Latents & $d=16$, $K=16$, $k_0=2$\\
Networks & 3-layer MLPs for $\mathbf{b}_{\boldsymbol{\psi}}$ and $\boldsymbol{\Delta}_{u,j,t}$, 2-layer MLPs for $\boldsymbol{\sigma}^2_{\boldsymbol{\psi}}$ and $\boldsymbol{\sigma}^2_{\varepsilon}$\\
Voxels and cells & $a_0=0.5$~m, $S=3$, $(a_1,a_2,a_3)=(1,2,8)$~m\\
Feedback & $\ell^\star=2$, $L_{\mathrm{q}}=8$, $\delta_{\min}=10^{-3}$\\
Fading blocks & $L=992$, $L_{\mathrm{p}}=32$, $n^{\mathrm{b}}=16$ for $B/N=1$\\
Digital layer & $\mathcal{R}=\{0.25,0.5,0.75,1,1.5,2,3,4\}$, $G=1.5$~dB, $\epsilon_{\mathrm{sw}}=\epsilon_{0}=\epsilon_{\mathrm{LA}}=0.1$\\
Training & $\beta_{\mathrm{Lov}}=0.5$, $\beta_{\mathrm{J}}=\beta_{\mathrm{S}}=1$, $M_{\mathrm{S}}=64$, $T_{\mathrm{w}}=8$, $T_{\mathrm{g}}=4$, AdamW with learning rate $10^{-3}$\\
\hline
\end{tabular}
\vspace{-0.8em}
\end{table}
\subsubsection{Network and Training Settings}
Each node adopts the CMX-B0 RGB-D encoder~\cite{zhang2023cmx} that is trained with single-frame labels and then frozen, while SegFormer-B0 and MobileNetV2 with RGB and depth inputs serve as lighter encoders.
The fusion center performs least-squares channel estimation and zero-forcing equalization, where the estimated block gains replace the perfect ones in decoding.
With the parameters in Table~\ref{tab:param}, a single model is trained at an SNR of $10$~dB for all SNRs and bandwidth ratios, where the bandwidth ratio of each training window is set to $1$ with probability $1/2$ and is otherwise drawn log-uniformly from $[1/16,1]$.

\subsubsection{Benchmarks}
The benchmarks include the multi-user SemCom schemes MU-DeepSC~\cite{xie2022mudeepsc} and VDDIB~\cite{shao2023vddib} together with the collaborative perception schemes Where2comm~\cite{hu2022where2comm} and SComCP~\cite{gan2026scomcp}.
MirrorComm~\cite{luo2026mirrorcomm} with world models at both ends is further compared, where the nodes are granted direct access to the reconstruction history of the fusion center.
On V2X-Sim, DeepJSCC~\cite{bourtsoulatze2019deepjscc} and DeepJSCC-WZ~\cite{yilmaz2024deepjsccwz} with the 3D semantic map as the decoder side information are also evaluated.
All schemes adopt the same node encoder, 3D points, and block-fading channel, where each benchmark token occupies one complex symbol and the decoded features are averaged over all previous frames within the same voxel.
In addition, the error-free bound refers to our scheme with all digital blocks correctly decoded and noiseless analog measurements.
The mIoU of the 3D semantic map over the observed voxels is adopted as the performance metric, where the gains are given as absolute differences.

\subsection{Verification of Theoretical Analysis}\label{subsec:verify}
\vspace{-0.25em}

Fig.~\ref{thm_verify} verifies Theorems~\ref{thm:wz} and~\ref{thm:pe} by Monte Carlo simulations, where the curves represent the analytical results and the markers represent the simulated results.
Fig.~\ref{thm_a} shows the mean square error~(MSE) along a measured direction for $d=16$ and $k=2$, where the simulated results match $\bar{\sigma}_{\mathrm{r}}^2$ in~\eqref{eq:thm1} with an average relative deviation of $0.18\%$.
In the low SNR regime, each curve converges to the predictive variance, since the measurements receive negligible weights in~\eqref{eq:infoform} and the estimate relies on the prior.
As the SNR increases, the MSE decays as $\gamma^{-1}\ln\gamma$ instead of $\gamma^{-1}$ for a non-fading channel, which reflects the penalty of deep fading on a single measurement.
Moreover, the MSE attained with $\sigma_{\mathrm{p}}^2=0.1$ at $-10$~dB requires an SNR of $14.7$~dB with $\sigma_{\mathrm{p}}^2=1$.
Thus, an accurate prediction provides an SNR gain of over $24$~dB.

\begin{figure*}[!t]
\centering
\includegraphics[scale=0.4]{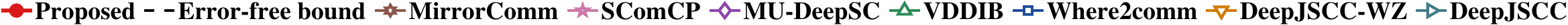}\\[3pt]
\subfloat[V2X-Sim.]{\includegraphics[width=0.32\textwidth]{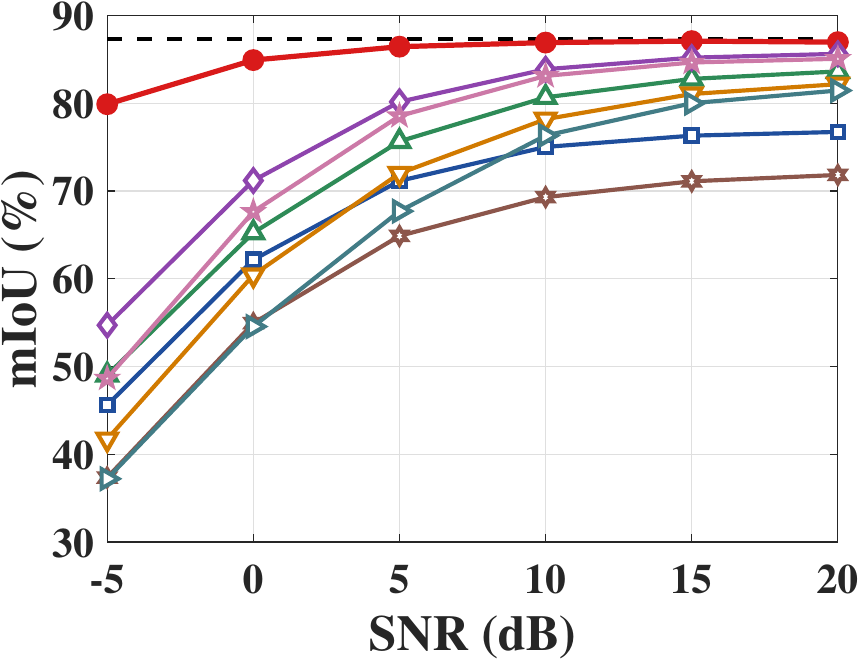}\label{snr_a}}\hfill
\subfloat[Close-range multi-UAV dataset.]{\includegraphics[width=0.32\textwidth]{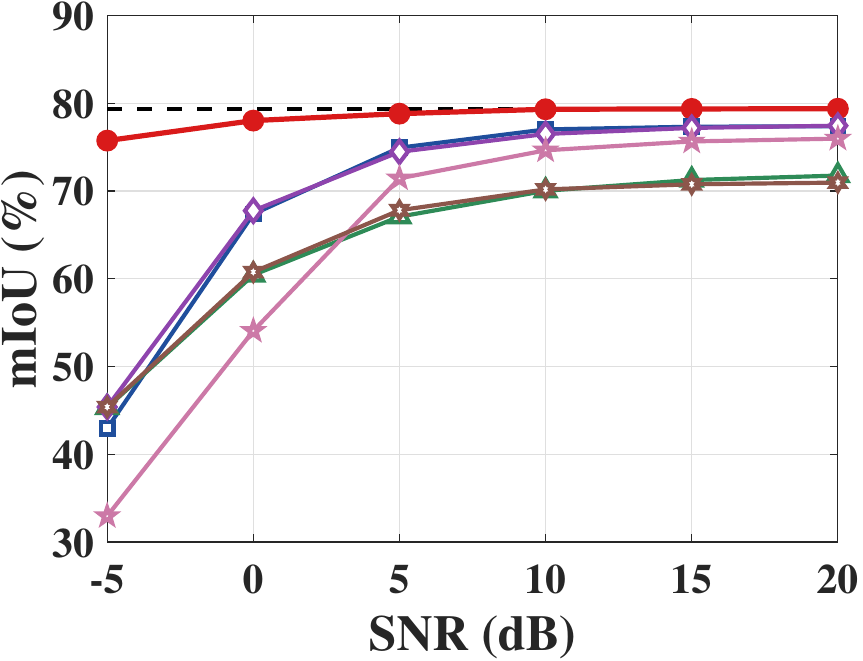}\label{snr_b}}\hfill
\subfloat[Wide-area multi-UAV dataset.]{\includegraphics[width=0.32\textwidth]{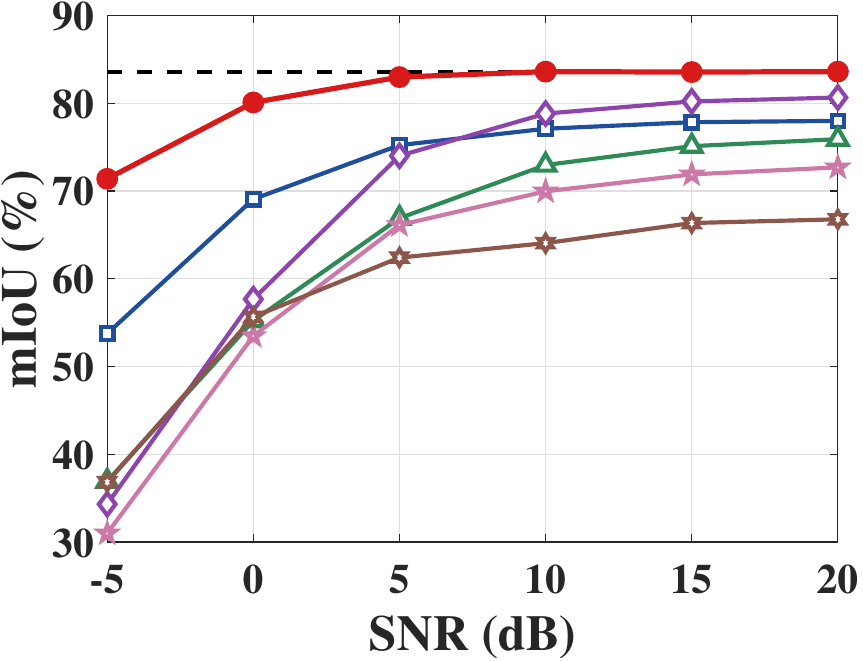}\label{snr_c}}
\vspace{-0.3em}
\caption{The mIoU of 3D semantic mapping versus the SNR at a bandwidth ratio of $1$.}
\label{snr_comp}
\vspace{-0.2em}
\end{figure*}
\begin{figure*}[!t]
\centering
\includegraphics[scale=0.4]{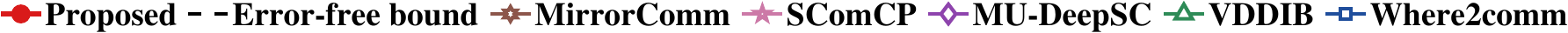}\\[3pt]
\subfloat[V2X-Sim.]{\includegraphics[width=0.32\textwidth]{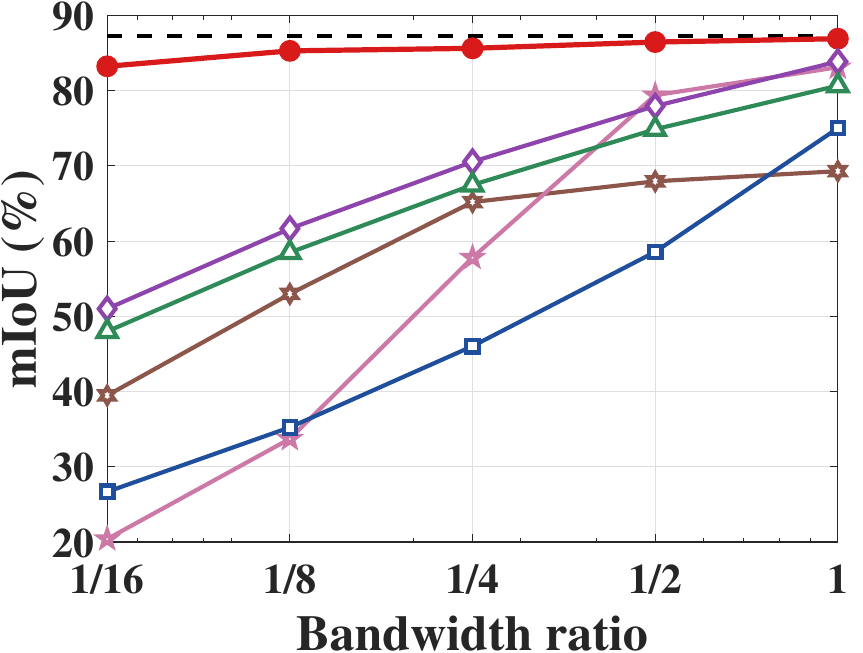}\label{bw_a}}\hfill
\subfloat[Close-range multi-UAV dataset.]{\includegraphics[width=0.32\textwidth]{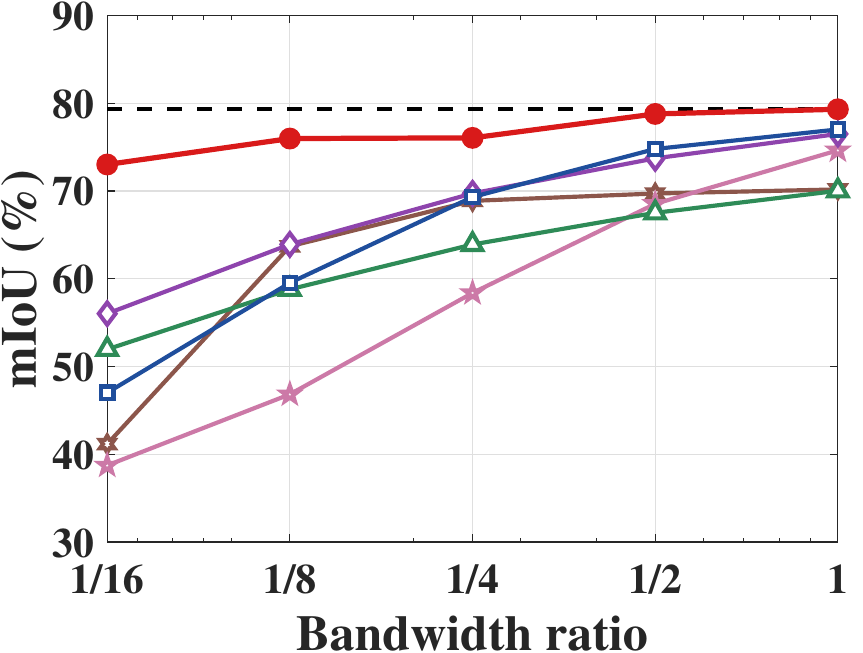}\label{bw_b}}\hfill
\subfloat[Wide-area multi-UAV dataset.]{\includegraphics[width=0.32\textwidth]{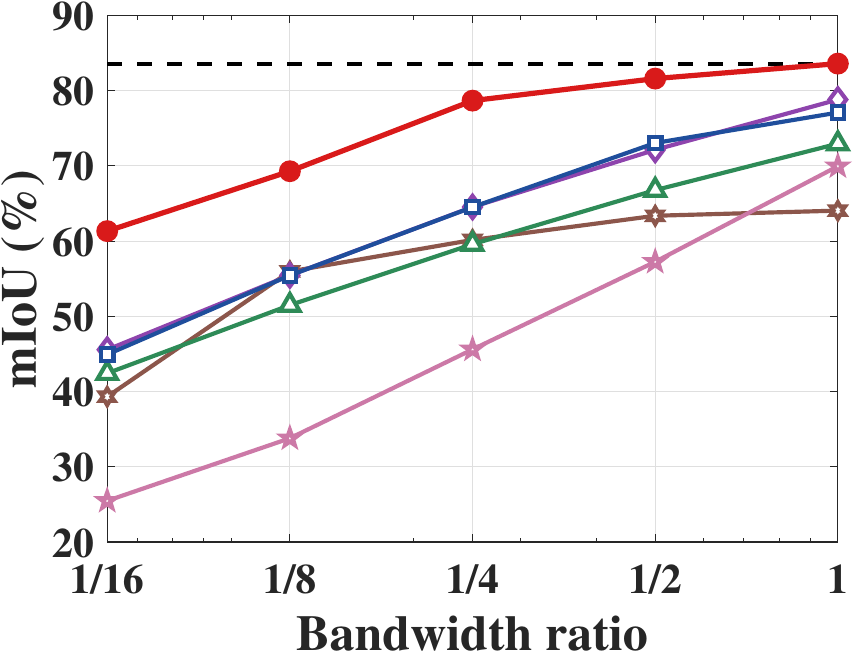}\label{bw_c}}
\vspace{-0.3em}
\caption{The mIoU of 3D semantic mapping versus the bandwidth ratio at an SNR of $10$~dB.}
\label{bw_comp}
\vspace{-0.8em}
\end{figure*}
Fig.~\ref{thm_b} shows the error probability of the fused decision versus the SNR for $D=2$, where the curves with the prior adopt $\sigma_{\mathrm{p}}^2=0.25$ and the simulated results agree with~\eqref{eq:thm2} within $2.5$ standard errors.
Without the prior, the error probability for $n=3$ decreases by a factor of $650$ from $10$~dB to $20$~dB, which exhibits the diversity order of $n$.
With the prior, the error probability is reduced by a factor of $9.7$ to $18.2$ over the entire SNR range, which exceeds the factor of $e^{\rho_{\mathrm{p}}}=7.4$ guaranteed by Theorem~\ref{thm:pe}.
Meanwhile, the slopes at high SNRs are retained since the prior is independent of fading.
At $-10$~dB, the prior reduces the error probability of a single measurement from $0.39$ to $0.021$, where the prior alone attains $Q(D/(2\sigma_{\mathrm{p}}))=0.023$.

In Fig.~\ref{thm_c} at $0$~dB, the prior with $\sigma_{\mathrm{p}}^2=0.25$ attains an error probability of $0.023$ without any measurement, which is comparable to $0.025$ achieved by five independent fading measurements without the prior.
Therefore, the world-model prior replaces several fading branches without consuming channel uses.
Moreover, the second and the fifth measurements without the prior reduce the error probability by $0.096$ and $0.016$, whereas the first measurement under $\sigma_{\mathrm{p}}^2=0.25$ provides a reduction of $0.008$.
The reductions agree with~\eqref{eq:margin} and support assigning the measurements to the positions with weak priors.

\subsection{Semantic Mapping Performance}\label{subsec:perf}
\vspace{-0.25em}

Fig.~\ref{snr_comp} shows the mIoU of 3D semantic mapping versus the SNR at a bandwidth ratio of $1$.
Our scheme achieves the highest mIoU on all datasets over the entire SNR range, and the performance gap increases as the SNR decreases.
At $0$~dB, the proposed scheme attains $84.9\%$ on V2X-Sim, $78.0\%$ on the close-range multi-UAV dataset, and $80.1\%$ on the wide-area multi-UAV dataset, and exceeds the strongest benchmark by $13.7\%$ on V2X-Sim and by over $10\%$ on both multi-UAV datasets.
From the perspective of the SNR, our scheme at $0$~dB exceeds the strongest benchmark at $10$~dB on all datasets and exceeds all benchmarks at $20$~dB on the close-range multi-UAV dataset, while the gap to the error-free bound at $10$~dB is $0.4\%$ on V2X-Sim and below $0.1\%$ on the other datasets.
The reason is that the benchmarks decode the features of each frame independently, and thus the decoding errors at low SNRs directly affect the semantic map.
For MirrorComm, the channel noise in the received residuals further accumulates in the history adopted by both ends.
In contrast, our scheme decodes both layers with the world-model predictions, where the prior and the signals accumulated over nodes and frames act as the diversity branches in Theorem~\ref{thm:pe}.
For instance, $46.2\%$ of the decisions are delivered in each frame at $-5$~dB on V2X-Sim, whereas the mIoU remains at $79.9\%$.

\begin{figure*}[!t]
\centering
\includegraphics[scale=0.4]{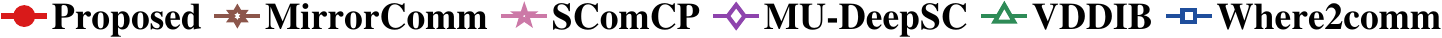}\\[3pt]
\subfloat[Link outages on V2X-Sim.]{\includegraphics[width=0.32\textwidth]{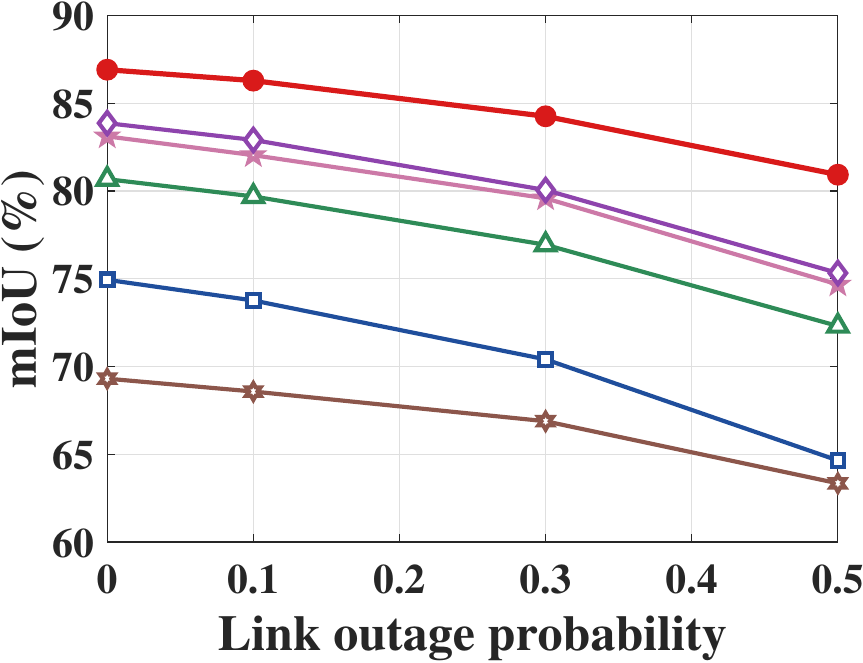}\label{net_a}}\hfill
\subfloat[Transmitting nodes on V2X-Sim.]{\includegraphics[width=0.32\textwidth]{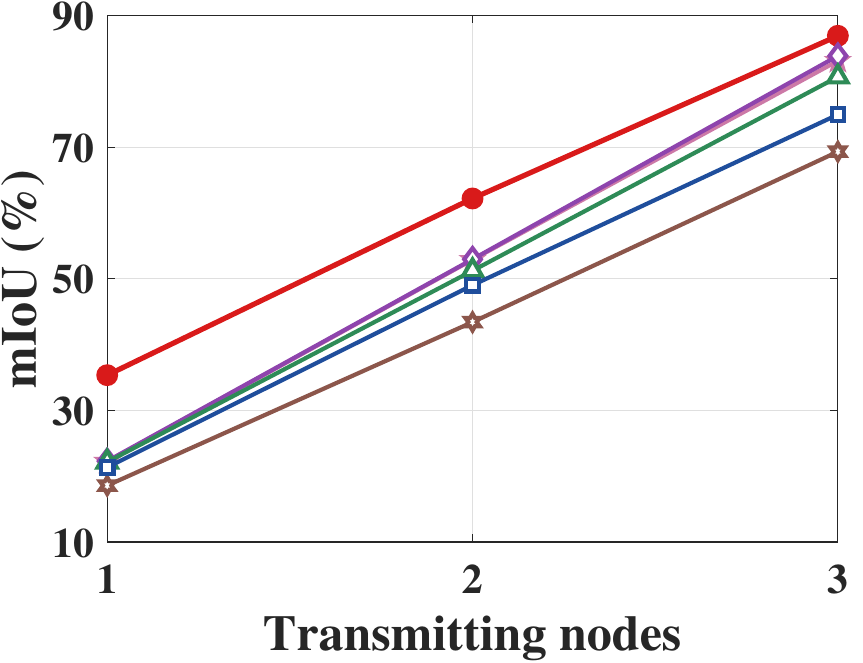}\label{net_b}}\hfill
\subfloat[UAVs on the wide-area dataset.]{\includegraphics[width=0.32\textwidth]{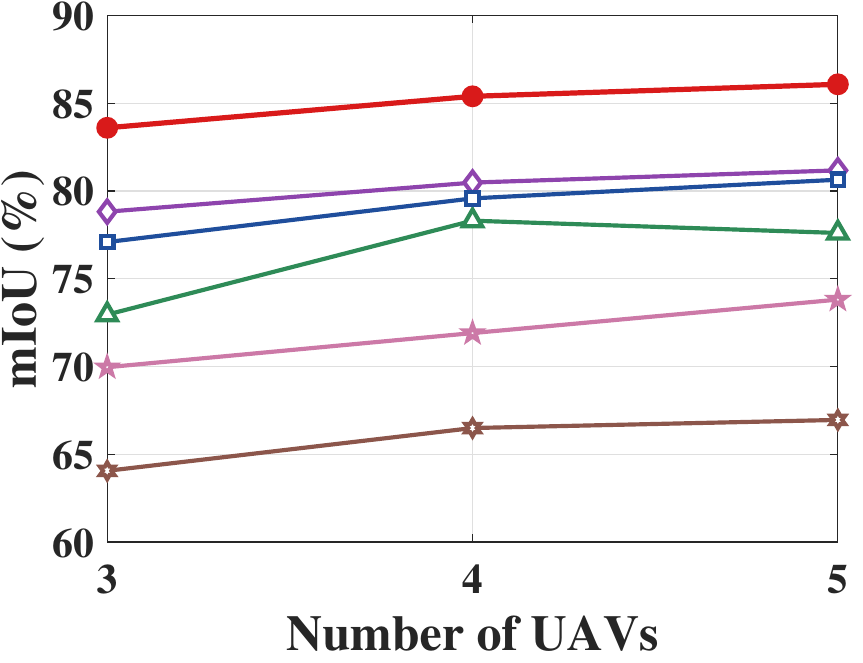}\label{net_c}}
\vspace{-0.3em}
\caption{The mIoU of 3D semantic mapping under link outages and different numbers of nodes at an SNR of $10$~dB.}
\label{net_comp}
\vspace{-0.8em}
\end{figure*}
Fig.~\ref{bw_comp} shows the mIoU versus the bandwidth ratio at an SNR of $10$~dB, where the mIoU of every benchmark drops rapidly as the bandwidth ratio decreases and our scheme degrades gracefully.
At a bandwidth ratio of $1/16$, the proposed scheme attains $83.2\%$ on V2X-Sim, $73.0\%$ on the close-range multi-UAV dataset, and $61.3\%$ on the wide-area multi-UAV dataset, and exceeds the strongest benchmark by $32.2\%$ on V2X-Sim and by at least $15.7\%$ on the multi-UAV datasets.
Moreover, our scheme reaches an mIoU of $85\%$ on V2X-Sim at a bandwidth ratio of $0.12$, which is not attained by any benchmark at a bandwidth ratio of $1$.
The robustness is explained by Theorem~\ref{thm:wz} and the adaptive partition between both layers.
With few measurements per token, the distortion in~\eqref{eq:thm1} is dominated by the predictive variance, and thus the positions without fresh signals are recovered from the world-model prediction.
Meanwhile, the Slepian--Wolf coded decisions convey the class information with the fewest channel uses, and consequently the proportion of the fading blocks occupied by the digital layer on V2X-Sim increases from $15.1\%$ at a bandwidth ratio of $1$ to $96.8\%$ at $1/8$.
At a bandwidth ratio of $1/16$ and an SNR of $10$~dB, $74.3\%$ of the decisions are still delivered within the single fading block of each node on V2X-Sim.
The fraction decreases to $54.6\%$ on the close-range multi-UAV dataset, where the aerial views require longer syndromes.

\begin{figure*}[!t]
\centering
\includegraphics[width=\textwidth]{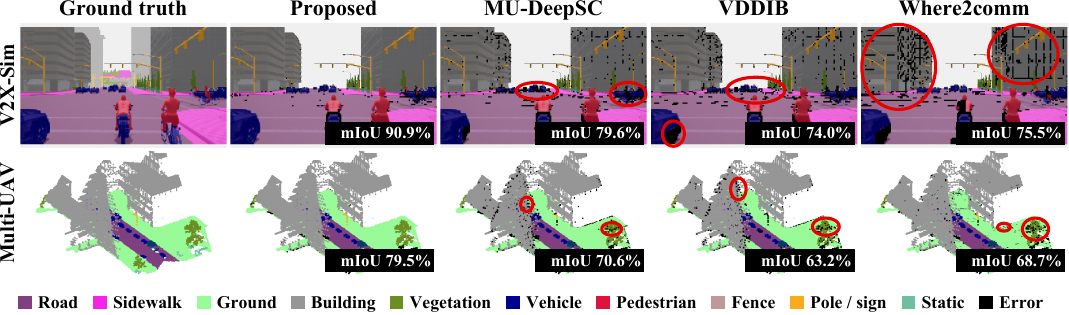}
\vspace{-0.4em}
\caption{Visual comparison of the semantic segmentation of a vehicle view on V2X-Sim and the 3D semantic map fused from three UAVs at an SNR of $0$~dB.}
\label{visual_map}
\vspace{-0.8em}
\end{figure*}
Figs.~\ref{net_a} and~\ref{net_b} evaluate the robustness on V2X-Sim, where the signals of each node in a frame are lost independently with a given outage probability or a subset of the nodes transmits.
All schemes are evaluated under the same outage realizations without retraining.
At an outage probability of $0.5$, our scheme maintains an mIoU of $80.9\%$, which exceeds the strongest benchmark by $5.6\%$ and is comparable to VDDIB without outage.
When $1$ or $2$ nodes transmit, the proposed scheme exceeds the strongest benchmark by $13.1\%$ and $9.2\%$, respectively.
Fig.~\ref{net_c} further presents the results on the wide-area multi-UAV dataset when the fourth and the fifth UAVs are added successively, where MU-DeepSC and VDDIB are retrained for each number of nodes and the other schemes adopt a single model.
The mIoU of our scheme increases from $83.6\%$ to $86.1\%$, whereas none of the benchmarks exceeds $81.2\%$.
The results agree with the fusion rule in~\eqref{eq:recur}, where a link outage removes the terms of the corresponding node and the measurements of a new node are added directly.
Moreover, the positions observed by the silent nodes are inferred from the previous frames and the multi-scale 3D context.

Finally, Fig.~\ref{visual_map} presents the visual results of different schemes at $0$~dB, where the misclassified positions are colored in black and the red circles highlight the main regions where the benchmarks fail.
Our scheme attains an mIoU of $90.9\%$ and $79.5\%$ in the vehicular and aerial scenes, and exceeds the three benchmarks by at least $8.9\%$.
The errors of the benchmarks cluster on the distant vehicles and the building facades, whereas the proposed scheme corrects such errors with the signals accumulated over nodes and frames.

\subsection{Complexity and Ablation Analysis}\label{subsec:ablation}
\vspace{-0.25em}

\begin{table}[!t]
\centering
\caption{Complexity of the Transmit Module and mIoU~(\%) With Different Node Encoders on V2X-Sim}
\label{tab:cost}
\vspace{-0.4em}
\setlength{\tabcolsep}{1.5pt}
\begin{tabular}{lcccccccc}
\hline
\multirow{2}{*}{\textbf{Scheme}} & \multicolumn{2}{c}{\textbf{Tx Module}} & \multicolumn{2}{c}{\textbf{MobileNetV2}} & \multicolumn{2}{c}{\textbf{SegFormer-B0}} & \multicolumn{2}{c}{\textbf{CMX-B0}} \\
\cline{2-9}
 & Params & MFLOPs & 0~dB & 10~dB & 0~dB & 10~dB & 0~dB & 10~dB \\
\hline
Where2comm & 3378 & 28.8 & 57.9 & 68.9 & 59.9 & 72.2 & 62.2 & 75.0 \\
VDDIB & 2434 & 70.8 & 57.1 & 70.3 & 61.9 & 75.8 & 65.2 & 80.7 \\
MU-DeepSC & 80706 & 2304.2 & 65.2 & 77.7 & 69.8 & 82.0 & 71.2 & 83.9 \\
SComCP & 119241 & 3215.5 & 63.1 & 77.4 & 65.1 & 81.3 & 67.6 & 83.1 \\
MirrorComm & 36488 & 892.6 & 49.7 & 66.8 & 50.4 & 67.9 & 54.9 & 69.3 \\
\textbf{Proposed} & \textbf{1210} & 46.9 & \textbf{79.0} & \textbf{81.2} & \textbf{82.8} & \textbf{85.0} & \textbf{84.9} & \textbf{86.9} \\
\hline
\end{tabular}
\vspace{-0.8em}
\end{table}
Table~\ref{tab:cost} compares the complexity of the transmit module behind the node encoder in terms of the number of parameters and the floating-point operations~(FLOPs), together with the mIoU under three node encoders.
With $1210$ parameters, the transmit module of our scheme is the smallest among all schemes, and the computation of the module is below $1/350$ of that of the CMX-B0 encoder.
With each encoder, the proposed scheme achieves the highest mIoU, where the gain over the strongest benchmark is $13.0\%$ to $13.8\%$ at $0$~dB and $3.0\%$ to $3.5\%$ at $10$~dB.
It is worth noting that our scheme with MobileNetV2 requires one fifth of the node computation of CMX-B0 and attains $79.0\%$ at $0$~dB, which exceeds the best result of $71.2\%$ achieved by the benchmarks with CMX-B0.
Therefore, exploiting the scene knowledge at the fusion center is more effective than strengthening the encoders at the nodes.
Furthermore, the nodes of our scheme do not run a world model, whereas the mIoU of MirrorComm at $10$~dB decreases from $69.3\%$ to $32.6\%$ on V2X-Sim when each node runs the world model with the local reconstruction instead of the history of the fusion center.
In terms of the overhead, the amount of the downlink feedback is $1.4$~kbits per frame at $10$~dB and $2.2$~kbits at $0$~dB on average, whereas the three nodes occupy $4.9\times 10^4$ complex symbols per frame in the uplink including the pilots.
Moreover, the world model processes a three-node frame in $33.9$~ms on an NVIDIA RTX~4090D GPU, which supports over $29$ frames per second.

\begin{table}[!t]
\centering
\caption{Ablation Study on V2X-Sim in Terms of mIoU~(\%)}
\label{tab:abl}
\vspace{-0.4em}
\setlength{\tabcolsep}{2.6pt}
\begin{tabular}{lccccc}
\hline
\textbf{Bandwidth ratio} & \multicolumn{2}{c}{\textbf{1}} & \multicolumn{2}{c}{\textbf{1/8}} & \textbf{1/16} \\
\cline{2-6}
\textbf{SNR} & $-5$~dB & 0~dB & 10~dB & 0~dB & 0~dB \\
\hline
\textbf{Proposed} & \textbf{79.9} & \textbf{84.9} & \textbf{85.3} & \textbf{73.3} & \textbf{66.0} \\
Framewise decoding & 63.5 & 78.6 & 78.4 & 40.6 & 29.8 \\
Digital layer w/o posterior & 78.2 & 84.4 & 84.8 & 69.7 & 48.0 \\
Analog layer alone & 77.1 & 80.9 & 69.8 & 62.2 & 53.2 \\
\hline
\end{tabular}
\vspace{-0.8em}
\end{table}
Table~\ref{tab:abl} compares our scheme with three variants on V2X-Sim, where each variant is retrained under the same settings.
In the first variant, the fusion center clears the world state at the beginning of each frame and decodes each frame independently, which corresponds to the case in Theorem~\ref{thm:pe} where the prior branch vanishes and $n$ denotes the number of measurements in the current frame.
The mIoU decreases from $79.9\%$ to $63.5\%$ at $-5$~dB with a bandwidth ratio of $1$, and from $66.0\%$ to $29.8\%$ at $0$~dB with a bandwidth ratio of $1/16$.
Both losses are the largest among the variants, which confirms that the world-model side information is the main source of the performance gain.
The gain relies on an accurate prediction, where $\mathcal{L}_{\mathrm{JEPA}}$ of $-0.34$~nats per dimension corresponds to a predictive variance of $19\%$ of the marginal variance by~\eqref{eq:nllvar}.
In the second variant, the decisions are coded with the context model in~\eqref{eq:swq} without the class posterior of the world model.
At $0$~dB with a bandwidth ratio of $1/16$, the fraction of the decisions delivered in each frame decreases from $20.5\%$ to $11.5\%$ and the mIoU decreases from $66.0\%$ to $48.0\%$.
In the third variant, the digital layer is removed, which reduces the mIoU from $85.3\%$ to $69.8\%$ at $10$~dB with a bandwidth ratio of $1/8$ and indicates that the digital decisions and the analog measurements are complementary.
Moreover, a uniform allocation instead of~\eqref{eq:alloc} reduces the mIoU by $3.2\%$ at $-5$~dB with a bandwidth ratio of $1$.

\section{Conclusion}\label{sec:concl}
\vspace{-0.25em}

In this paper, we proposed a multi-node HDA SemCom framework assisted by a 3D JEPA world model, where the fusion center exploited the world-model predictions as the side information for decoding both layers, while the lightweight nodes remained stateless.
A closed-form expression of the MMSE distortion was derived for analog decoding with the world-model prior under Rayleigh block fading, which determined the fusion update and the JEPA training criterion.
Moreover, the error probability of the fused semantic decision was derived in an exact integral form, which revealed that the world-model prior was equivalent to a non-fading diversity branch.
Based on the analysis, a probabilistic 3D JEPA world model was developed with an end-to-end learning algorithm.
Simulation results verified that the proposed framework significantly improved the accuracy of 3D semantic mapping at low SNRs and small bandwidth ratios, and maintained the advantage under link outages and lightweight node encoders.

\begin{appendices}

\section{Proof of Theorem~\ref{thm:wz}}\label{app:thm1}
\vspace{-0.25em}

The $k$ rows of $\mathbf{A}$ are first completed to an orthonormal basis of $\mathbb{R}^d$, which forms an orthogonal matrix $\mathbf{O}=[\mathbf{A}\T,\mathbf{A}_\perp\T]\T$ with $\mathbf{A}_\perp\in\mathbb{R}^{(d-k)\times d}$.
Let $\breve{\mathbf{z}}=\mathbf{O}(\mathbf{z}-\hat{\mathbf{m}})=[\breve{\mathbf{z}}_{\mathrm{m}}\T,\breve{\mathbf{z}}_\perp\T]\T$ with $\breve{\mathbf{z}}_{\mathrm{m}}=\mathbf{A}(\mathbf{z}-\hat{\mathbf{m}})$ and $\breve{\mathbf{z}}_\perp=\mathbf{A}_\perp(\mathbf{z}-\hat{\mathbf{m}})$.
Due to $\mathbf{O}\mathbf{O}\T=\mathbf{I}_d$, the entries of $\breve{\mathbf{z}}\sim\Nc(\mathbf{0},\sigma_{\mathrm{p}}^2\mathbf{I}_d)$ are independent, and the measurements satisfy $\mathbf{r}-\mathbf{A}\hat{\mathbf{m}}=\breve{\mathbf{z}}_{\mathrm{m}}+\mathbf{w}$.
Since $\|\mathbf{z}-\hat{\mathbf{z}}\|^2=\|\mathbf{O}(\mathbf{z}-\hat{\mathbf{z}})\|^2$ holds for any $\hat{\mathbf{z}}$, the distortion is decomposed as
\begin{equation}\label{eq:A1}
\begin{aligned}
\Ex\big[\|\mathbf{z}-\Ex[\mathbf{z}\mid\mathbf{r},\mathbf{X}]\|^2\big]
&=\Ex\big[\|\breve{\mathbf{z}}_\perp-\Ex[\breve{\mathbf{z}}_\perp\mid\mathbf{r},\mathbf{X}]\|^2\big]\\
&\quad+\Ex\big[\|\breve{\mathbf{z}}_{\mathrm{m}}-\Ex[\breve{\mathbf{z}}_{\mathrm{m}}\mid\mathbf{r},\mathbf{X}]\|^2\big].
\end{aligned}
\end{equation}

For the first term in~\eqref{eq:A1}, $\breve{\mathbf{z}}_\perp$ is independent of $(\breve{\mathbf{z}}_{\mathrm{m}},\mathbf{w},\mathbf{X})$, whereas $(\mathbf{r},\mathbf{X})$ is a function of $(\breve{\mathbf{z}}_{\mathrm{m}},\mathbf{w},\mathbf{X})$.
Thus, we have $\Ex[\breve{\mathbf{z}}_\perp\mid\mathbf{r},\mathbf{X}]=\mathbf{0}$, and the first term equals $\Ex[\|\breve{\mathbf{z}}_\perp\|^2]=(d-k)\sigma_{\mathrm{p}}^2$.
For the second term, $\breve{\mathbf{z}}_{\mathrm{m}}\sim\Nc(\mathbf{0},\sigma_{\mathrm{p}}^2\mathbf{I}_k)$ is independent of $\mathbf{w}$ given $\mathbf{X}$, and thus the $i$-th entry $\breve{z}_{\mathrm{m},i}$ of $\breve{\mathbf{z}}_{\mathrm{m}}$ and the $i$-th measurement are jointly Gaussian and independent of the other entries.
By the conditional variance of the Gaussian distribution, the $i$-th entry satisfies
\begin{equation}\label{eq:A3b}
\operatorname{Var}\big[\breve{z}_{\mathrm{m},i}\mid\mathbf{r},\mathbf{X}\big]=\frac{\sigma_{\mathrm{p}}^2(\gamma X_i)^{-1}}{\sigma_{\mathrm{p}}^2+(\gamma X_i)^{-1}}=\frac{\sigma_{\mathrm{p}}^2}{1+\gamma\sigma_{\mathrm{p}}^2X_i}.
\end{equation}
Taking the expectation of~\eqref{eq:A3b} over $\mathbf{X}$ yields
\begin{equation}\label{eq:A4}
\Ex\big[\|\breve{\mathbf{z}}_{\mathrm{m}}-\Ex[\breve{\mathbf{z}}_{\mathrm{m}}\mid\mathbf{r},\mathbf{X}]\|^2\big]=\sum_{i=1}^{k}\Ex\!\left[\frac{\sigma_{\mathrm{p}}^2}{1+\gamma\sigma_{\mathrm{p}}^2X_i}\right],
\end{equation}
which depends on the marginal distribution of each $X_i$ and thus remains valid when several measurements share the gain of the same block.
With $\varsigma=1/(\gamma\sigma_{\mathrm{p}}^2)$, the expectation over the exponential distribution with unit mean is calculated as
\begin{equation}\label{eq:A5}
\begin{aligned}
\Ex\!\left[\frac{\sigma_{\mathrm{p}}^2}{1+\gamma\sigma_{\mathrm{p}}^2 X}\right]
&=\frac{1}{\gamma}\int_0^\infty\frac{e^{-x}}{x+\varsigma}\,\rmd x\\
&=\frac{e^{\varsigma}}{\gamma}\int_{\varsigma}^\infty\frac{e^{-s}}{s}\,\rmd s
=\frac{e^{\varsigma}}{\gamma}E_1(\varsigma),
\end{aligned}
\end{equation}
where the second step follows from the substitution $s=x+\varsigma$.
Substituting~\eqref{eq:A5} into~\eqref{eq:A4} and combining both terms in~\eqref{eq:A1} lead to~\eqref{eq:thm1}, which completes the proof.

\section{Proof of Theorem~\ref{thm:pe}}\label{app:thm2}
\vspace{-0.25em}

Let $\mathbf{X}=\diag(X_1,\dots,X_n)$ and $\hat{m}=\vartheta+w_0$ with $w_0\sim\Nc(0,\sigma_{\mathrm{p}}^2)$, where $w_0,w_1,\dots,w_n$ are mutually independent given $\mathbf{X}$.
Given $\mathbf{X}$, $\hat{m}$ and $\{r_i\}_{i=1}^{n}$ are independent Gaussian observations of $\vartheta$ with the variances $\sigma_{\mathrm{p}}^2$ and $1/(\gamma X_i)$, respectively.
Thus, the LLR of $\hat{m}$ and $\mathbf{r}=[r_1,\dots,r_n]\T$ is
\begin{equation}\label{eq:B1}
\begin{aligned}
\ln\frac{p(\hat{m},\mathbf{r}\mid\vartheta=D/2,\mathbf{X})}{p(\hat{m},\mathbf{r}\mid\vartheta=-D/2,\mathbf{X})}
&=\frac{D\hat{m}}{\sigma_{\mathrm{p}}^2}+\gamma D\sum_{i=1}^{n}X_i r_i=Dh,
\end{aligned}
\end{equation}
which has the same sign as $h$.
Therefore, $\hat{\vartheta}=\frac{D}{2}\operatorname{sign}(h)$ is the MAP decision under equal prior probabilities.

Let $J_{\mathbf{X}}=\sigma_{\mathrm{p}}^{-2}+\gamma\sum_{i=1}^{n}X_i$.
Given $\vartheta$ and $\mathbf{X}$, the statistic in~\eqref{eq:hstat} is rewritten as
\begin{equation}\label{eq:B2}
h=\vartheta J_{\mathbf{X}}+\frac{w_0}{\sigma_{\mathrm{p}}^2}+\gamma\sum_{i=1}^{n}X_i w_i,
\end{equation}
where the noise term is a zero-mean Gaussian variable with variance $\sigma_{\mathrm{p}}^{-2}+\sum_{i=1}^{n}(\gamma X_i)^2/(\gamma X_i)=J_{\mathbf{X}}$.
As a result, we have $h\mid\vartheta,\mathbf{X}\sim\Nc(\vartheta J_{\mathbf{X}},J_{\mathbf{X}})$.
By the symmetry under $(\vartheta,\hat{m},\mathbf{r})\mapsto(-\vartheta,-\hat{m},-\mathbf{r})$, the conditional error probability equals that of the event $h<0$ under $\vartheta=D/2$ as
\begin{equation}\label{eq:B4}
\begin{aligned}
\Pr\{\hat{\vartheta}\ne\vartheta\mid\mathbf{X}\}
&=\Pr\!\left\{h<0\,\middle|\,\vartheta=\frac{D}{2},\mathbf{X}\right\}\\
&=Q\!\left(\frac{D}{2}\sqrt{J_{\mathbf{X}}}\right).
\end{aligned}
\end{equation}
Then, Craig's formula $Q(x)=\frac{1}{\pi}\int_0^{\pi/2}\exp\big(-\frac{x^2}{2\sin^2\phi}\big)\rmd\phi$ for $x\ge 0$~\cite{craig1991new} is applied to~\eqref{eq:B4} with $D^2 J_{\mathbf{X}}/8=\rho_{\mathrm{p}}+\rho_{\mathrm{m}}\sum_{i=1}^{n}X_i$.
Since the resulting integrand is non-negative, the expectation over $\mathbf{X}$ and the integral over $\phi$ are interchangeable by Tonelli's theorem.
With the independence of $X_1,\dots,X_n$ and the moment generating function of the exponential distribution with unit mean, we obtain
\begin{equation}\label{eq:B6}
\begin{aligned}
P_{\mathrm{e}}&=\frac{1}{\pi}\int_0^{\pi/2}e^{-\rho_{\mathrm{p}}/\sin^2\phi}\prod_{i=1}^{n}\Ex\big[e^{-\rho_{\mathrm{m}}X_i/\sin^2\phi}\big]\rmd\phi\\
&=\frac{1}{\pi}\int_0^{\pi/2}e^{-\rho_{\mathrm{p}}/\sin^2\phi}\left(1+\frac{\rho_{\mathrm{m}}}{\sin^2\phi}\right)^{\!-n}\rmd\phi,
\end{aligned}
\end{equation}
which is equivalent to~\eqref{eq:thm2} and completes the proof.

\end{appendices}

\bibliographystyle{IEEEtran}
\bibliography{reference}

@IEEEtranBSTCTL{IEEEexample:BSTcontrol,
  CTLuse_forced_etal       = "yes",
  CTLmax_names_forced_etal = "6",
  CTLnames_show_etal       = "1",
  CTLdash_repeated_names   = "no"
}

@article{liu2022isac,
  author={Liu, Fan and Cui, Yuanhao and Masouros, Christos and Xu, Jie and Han, Tony Xiao and Eldar, Yonina C. and Buzzi, Stefano},
  journal={IEEE J. Sel. Areas Commun.},
  title={Integrated Sensing and Communications: Toward Dual-Functional Wireless Networks for {6G} and Beyond},
  year={2022},
  volume={40},
  number={6},
  pages={1728--1767},
  month={Jun.}
}

@misc{bai2026cosmic,
  author={Bai, Yunfan and Qian, Yuwen and Zeng, Cheng and Mei, Zhen and Yang, Zhaohui and Zhu, Wei and Zhang, Shuning and Shu, Feng},
  title={Covert Semantic Transmission in {ISAC}: Dual-Functional Waveform Design and Rectified Flow-Assisted Recovery},
  year={2026},
  note={{arXiv}:2607.25354}
}

@article{li2022v2xsim,
  author={Li, Yiming and Ma, Dekun and An, Ziyan and Wang, Zixun and Zhong, Yiqi and Chen, Siheng and Feng, Chen},
  journal={IEEE Robot. Autom. Lett.},
  title={{V2X-Sim}: Multi-Agent Collaborative Perception Dataset and Benchmark for Autonomous Driving},
  year={2022},
  volume={7},
  number={4},
  pages={10{}914--10{}921},
  month={Oct.}
}

@article{tang2026multiview,
  author={Tang, Yao and Zhu, Guangxu and Shen, Chao and Chan, Tse-Tin and Lok, Tat-Ming},
  journal={IEEE Trans. Mobile Comput.},
  title={Multi-View Edge Inference in Low-Altitude Airspace: Joint {UAV} Deployment and Model Architecture Optimization},
  year={2026},
  volume={25},
  number={12},
  pages={22{}885--22{}899},
  month={Dec.}
}

@article{gunduz2023beyond,
  author={G{\"u}nd{\"u}z, Deniz and Qin, Zhijin and Aguerri, Inaki Estella and Dhillon, Harpreet S. and Yang, Zhaohui and Yener, Aylin and Wong, Kai-Kit and Chae, Chan-Byoung},
  journal={IEEE J. Sel. Areas Commun.},
  title={Beyond Transmitting Bits: Context, Semantics, and Task-Oriented Communications},
  year={2023},
  volume={41},
  number={1},
  pages={5--41},
  month={Jan.}
}

@article{bourtsoulatze2019deepjscc,
  author={Bourtsoulatze, Eirina and Burth Kurka, David and G{\"u}nd{\"u}z, Deniz},
  journal={IEEE Trans. Cogn. Commun. Netw.},
  title={Deep Joint Source-Channel Coding for Wireless Image Transmission},
  year={2019},
  volume={5},
  number={3},
  pages={567--579},
  month={Sep.}
}

@article{xie2022mudeepsc,
  author={Xie, Huiqiang and Qin, Zhijin and Tao, Xiaoming and Letaief, Khaled B.},
  journal={IEEE J. Sel. Areas Commun.},
  title={Task-Oriented Multi-User Semantic Communications},
  year={2022},
  volume={40},
  number={9},
  pages={2584--2597},
  month={Sep.}
}

@inproceedings{hu2022where2comm,
  author={Hu, Yue and Fang, Shaoheng and Lei, Zixing and Zhong, Yiqi and Chen, Siheng},
  booktitle={Proc. Adv. Neural Inf. Process. Syst. (NeurIPS)},
  title={{Where2comm}: Communication-Efficient Collaborative Perception via Spatial Confidence Maps},
  year={2022},
  volume={35},
  pages={4874--4886}
}

@article{gan2026scomcp,
  author={Gan, Jipeng and Sheng, Yucheng and Zhang, Hua and Liang, Le and Ye, Hao and Guo, Chongtao and Jin, Shi},
  journal={IEEE Trans. Veh. Technol.},
  title={{SComCP}: Task-Oriented Semantic Communication for Collaborative Perception},
  year={2026},
  volume={75},
  number={7},
  pages={13{}080--13{}094},
  month={Jul.}
}

@article{gan2026cods,
  author={Gan, Jipeng and Liang, Le and Zhang, Hua and Guo, Chongtao and Jin, Shi},
  journal={IEEE Trans. Wireless Commun.},
  title={{CoDS}: Collaborative Perception via Digital Semantic Communication},
  year={2026},
  volume={25},
  pages={18{}229--18{}245},
  month={Jun.}
}

@article{xie2025hda,
  author={Xie, Huiqiang and Qin, Zhijin and Han, Zhu and Letaief, Khaled B.},
  journal={IEEE J. Sel. Areas Commun.},
  title={Hybrid Digital-Analog Semantic Communications},
  year={2025},
  volume={43},
  number={7},
  pages={2478--2492},
  month={Jul.}
}

@article{wu2026mmfusion,
  author={Wu, Minghui and Gao, Zhen},
  journal={IEEE J. Sel. Areas Commun.},
  title={{E2E} Learning Massive {MIMO} for Multimodal Semantic Non-Orthogonal Transmission and Fusion},
  year={2025},
  volume={44},
  pages={2638--2653},
  month={Dec.}
}

@article{shao2023vddib,
  author={Shao, Jiawei and Mao, Yuyi and Zhang, Jun},
  journal={IEEE Trans. Wireless Commun.},
  title={Task-Oriented Communication for Multidevice Cooperative Edge Inference},
  year={2023},
  volume={22},
  number={1},
  pages={73--87},
  month={Jan.}
}

@article{liu2024airpooling,
  author={Liu, Zhiyan and Lan, Qiao and Kal{\o}r, Anders E. and Popovski, Petar and Huang, Kaibin},
  journal={IEEE Trans. Wireless Commun.},
  title={Over-the-Air Multi-View Pooling for Distributed Sensing},
  year={2024},
  volume={23},
  number={7},
  pages={7652--7667},
  month={Jul.}
}

@article{ren2024incop,
  author={Ren, Shunli and Lei, Zixing and Wang, Zi and Dianati, Mehrdad and Wang, Yafei and Chen, Siheng and Zhang, Wenjun},
  journal={IEEE Trans. Intell. Veh.},
  title={Interruption-Aware Cooperative Perception for {V2X} Communication-Aided Autonomous Driving},
  year={2024},
  volume={9},
  number={4},
  pages={4698--4714},
  month={Apr.}
}

@article{slepian1973noiseless,
  author={Slepian, David and Wolf, Jack},
  journal={IEEE Trans. Inf. Theory},
  title={Noiseless Coding of Correlated Information Sources},
  year={1973},
  volume={19},
  number={4},
  pages={471--480},
  month={Jul.}
}

@article{wyner1976rate,
  author={Wyner, Aaron D. and Ziv, Jacob},
  journal={IEEE Trans. Inf. Theory},
  title={The Rate-Distortion Function for Source Coding With Side Information at the Decoder},
  year={1976},
  volume={22},
  number={1},
  pages={1--10},
  month={Jan.}
}

@article{shi2025rwzc,
  author={Shi, Yuxuan and Shao, Shuo and Wu, Yongpeng and Zhang, Wenjun and Debbah, M{\'e}rouane},
  journal={IEEE J. Sel. Areas Commun.},
  title={{RWZC}: A Model-Driven Approach for Learning-Based Robust {Wyner-Ziv} Coding},
  year={2025},
  volume={43},
  number={7},
  pages={2364--2378},
  month={Jul.}
}

@inproceedings{yilmaz2024deepjsccwz,
  author={Yilmaz, Selim F. and Ozyilkan, Ezgi and G{\"u}nd{\"u}z, Deniz and Erkip, Elza},
  booktitle={Proc. IEEE Int. Conf. Mach. Learn. Commun. Netw. (ICMLCN)},
  title={Distributed Deep Joint Source-Channel Coding With Decoder-Only Side Information},
  year={2024},
  pages={139--144}
}

@article{xie2023memory,
  author={Xie, Huiqiang and Qin, Zhijin and Li, Geoffrey Ye},
  journal={IEEE J. Sel. Areas Commun.},
  title={Semantic Communication With Memory},
  year={2023},
  volume={41},
  number={8},
  pages={2658--2669},
  month={Aug.}
}

@article{jiang2026wmsemcom,
  author={Jiang, Peiwen and Guo, Jiajia and Wen, Chao-Kai and Jin, Shi and Zhang, Jun},
  journal={IEEE Trans. Commun.},
  title={Semantic Communications With World Models},
  year={2026},
  volume={74},
  pages={11{}613--11{}627},
  month={Jul.}
}

@misc{luo2026mirrorcomm,
  author={Luo, Shenghan and Xu, Yin and Zhang, Cixiao and Wang, Yang and Cao, Yujie and Xiao, Zhuoran and Zhang, Wenjun},
  title={{MirrorComm}: A Communication-Efficient Cooperative Perception Framework via Mirrored World Models},
  year={2026},
  note={{arXiv}:2611.02405}
}

@misc{lecun2022path,
  author={LeCun, Yann},
  title={A Path Towards Autonomous Machine Intelligence},
  year={2022},
  month={Jun.},
  howpublished={OpenReview, version 0.9.2},
  url={https://openreview.net/forum?id=BZ5a1r-kVsf}
}

@article{girgis2026tsjepa,
  author={Girgis, Abanoub M. and Valcarce, Alvaro and Bennis, Mehdi},
  journal={IEEE Internet Things J.},
  title={Time-Series {JEPA} for Predictive Remote Control Under Capacity-Limited Networks},
  year={2026},
  volume={13},
  number={7},
  pages={14{}617--14{}632},
  month={Apr.}
}

@article{mayumu2026v2xjepa,
  author={Mayumu, Nicanor and Deng, Xiaoheng and Bagula, Bigomokero Antoine and {ur Rehman Khan}, Saif and Mukala, Patrick},
  journal={IEEE Internet Things J.},
  title={{V2X-JEPA}: Self-Supervised Multiagent Joint Embedding Predictive Architecture for Robust Vehicle-to-Everything Perception},
  year={2026},
  volume={13},
  number={8},
  pages={16{}609--16{}620},
  month={Apr.}
}

@article{chair1986optimal,
  author={Chair, Z. and Varshney, P. K.},
  journal={IEEE Trans. Aerosp. Electron. Syst.},
  title={Optimal Data Fusion in Multiple Sensor Detection Systems},
  year={1986},
  volume={AES-22},
  number={1},
  pages={98--101},
  month={Jan.}
}

@article{varodayan2006rate,
  author={Varodayan, David and Aaron, Anne and Girod, Bernd},
  journal={Signal Process.},
  title={Rate-Adaptive Codes for Distributed Source Coding},
  year={2006},
  volume={86},
  number={11},
  pages={3123--3130},
  month={Nov.}
}

@misc{balestriero2025lejepa,
  author={Balestriero, Randall and LeCun, Yann},
  title={{LeJEPA}: Provable and Scalable Self-Supervised Learning Without the Heuristics},
  year={2025},
  note={{arXiv}:2511.08544}
}

@article{zhang2023cmx,
  author={Zhang, Jiaming and Liu, Huayao and Yang, Kailun and Hu, Xinxin and Liu, Ruiping and Stiefelhagen, Rainer},
  journal={IEEE Trans. Intell. Transp. Syst.},
  title={{CMX}: Cross-Modal Fusion for {RGB-X} Semantic Segmentation With Transformers},
  year={2023},
  volume={24},
  number={12},
  pages={14{}679--14{}694},
  month={Dec.}
}

@inproceedings{craig1991new,
  author={Craig, John W.},
  booktitle={Proc. IEEE Mil. Commun. Conf. (MILCOM)},
  title={A New, Simple and Exact Result for Calculating the Probability of Error for Two-Dimensional Signal Constellations},
  year={1991},
  pages={571--575}
}

@article{wilson2010hdawz,
  author={Wilson, Makesh Pravin and Narayanan, Krishna and Caire, Giuseppe},
  journal={IEEE Trans. Inf. Theory},
  title={Joint Source Channel Coding With Side Information Using Hybrid Digital Analog Codes},
  year={2010},
  volume={56},
  number={10},
  pages={4922--4940},
  month={Oct.}
}

@inproceedings{berman2018lovasz,
  author={Berman, Maxim and Rannen Triki, Amal and Blaschko, Matthew B.},
  booktitle={Proc. IEEE/CVF Conf. Comput. Vis. Pattern Recognit. (CVPR)},
  title={The {Lov\'{a}sz-Softmax} Loss: A Tractable Surrogate for the Optimization of the Intersection-Over-Union Measure in Neural Networks},
  year={2018},
  pages={4413--4421}
}

\end{document}